\documentclass[conference]{IEEEtran}
\IEEEoverridecommandlockouts
\usepackage{lipsum}
\usepackage{cite}
\usepackage{amsmath,amssymb,amsfonts}
\usepackage{algorithmic}
\usepackage{graphicx}
\usepackage{textcomp}
\usepackage{xcolor}
\usepackage{booktabs}
\def\BibTeX{{\rm B\kern-.05em{\sc i\kern-.025em b}\kern-.08em
    T\kern-.1667em\lower.7ex\hbox{E}\kern-.125emX}}
\begin{document}



\title{
ClusterEncoder: Structured Latent Representation Learning for Memory-Centric and Compute-in-Memory AI Architectures
\\
{\footnotesize \textsuperscript{*}
}
}





\author{\IEEEauthorblockN{ Sara Ameli}
\IEEEauthorblockA{
\textit{Forschungszentrum Jülich GmbH,
}\\
Jülich, Germany\\
0000-0002-7723-0838}
}
\maketitle
\begin{abstract}
Autoencoders provide compact latent representations of high-dimensional data, but their continuous embeddings can be costly to store and process in resource-constrained AI systems. This paper introduces ClusterEncoder, a prototype-based framework that organizes latent representations around representative vectors while preserving within-cluster variation. The framework connects continuous representation learning with soft clustering and vector quantization and can be applied to different encoder architectures.

We investigate fully connected, convolutional, and pretrained feature-extraction architectures using K-means, Gaussian mixture models (GMMs), and fuzzy C-means (FCM) on MNIST and STL-10. We also evaluate a two-stage variational autoencoder (VAE)–GMM approach against jointly trained VAE models. Results demonstrate that clustering performance depends on the interaction between representation quality and the clustering algorithm. On MNIST, GMM generally achieves the strongest performance among the evaluated clustering methods. The VAE–GMM approach also outperforms the evaluated Joint-VAE configurations across ACC, NMI, ARI, and AMI for both dense and convolutional encoders. On STL-10, pretrained and self-supervised representations show strong clustering performance.

Finally, we present an analytical assessment of prototype storage and assignment computation for SRAM, compute-in-memory, and content-addressable memory architectures. The estimates highlight potential efficiency benefits and trade-offs involving prototype count, numerical precision, and peripheral overhead. Overall, this work examines the relationship between latent-space clustering performance and hardware-aware prototype-based inference.
\end{abstract}

\section{Introduction}
Clustering and representation learning are fundamental components of modern machine learning, underpinning a wide range of applications in computer vision, speech processing, and natural language understanding. Traditional clustering algorithms, such as K-means, often struggle to identify meaningful structures in high-dimensional data due to the curse of dimensionality and limitations of a predefined feature space \cite{steinbach2004challenges}.
Representation learning addresses these challenges by transforming raw data into compact and informative latent spaces that facilitate clustering, classification, and downstream analysis \cite{bengio2013representation}. Consequently, research has increasingly shifted from applying clustering to fixed representations toward jointly learning latent features and cluster structures in an unsupervised manner.

Recent advances in deep learning have substantially improved representation learning through hierarchical feature extraction and nonlinear feature transformation. Autoencoder-based approaches and deep clustering frameworks have demonstrated considerable success in discovering meaningful latent structures\cite{hinton2006reducing, guo2018deep}. Deep Embedded Clustering (DEC) \cite{xie2016unsupervised} pioneered the joint optimization of latent representations and cluster assignments, while subsequent methods improved clustering performance through local structure preservation \cite{guo2017improved}, clustering-aware objectives \cite{yang2017towards}, and hierarchical organization of latent spaces\cite{mautz2020deepect}. 
More recently, contrastive and self-supervised learning paradigms have further enhanced representation quality, producing latent spaces with stronger discriminative properties and improved clustering performance \cite{chang2019deep, jiang2020speech, ren2024deep}. Despite these advances, most deep clustering approaches primarily optimize representation quality, with comparatively less emphasis on the memory and computational constraints associated with deploying such models on resource-constrained hardware.

This limitation becomes particularly important as deep learning moves toward edge devices and memory-constrained AI accelerators. In conventional computing architectures, data movement between memory and processing units can consume substantially more energy than arithmetic operations, with off-chip DRAM access often costing several orders of magnitude more energy than a multiply-accumulate (MAC) operation. As model complexity increases, intermediate feature maps and latent representations generate considerable memory traffic, creating bottlenecks in energy consumption, throughput, and storage capacity. These challenges motivate the development of compact and hardware-efficient representations that retain the information required for reliable learning and inference while reducing memory access and data movement.

Compute-in-memory (CIM) and other memory-centric architectures have emerged as promising alternatives to conventional von Neumann computing by bringing computation closer to, or directly into, the memory array. In particular, Content-Addressable Memories (CAMs) support parallel search by comparing an input query against multiple stored entries simultaneously, rather than retrieving data through conventional address-based access. This intrinsic parallelism makes CAMs attractive for similarity search workloads, including clustering, nearest-neighbor retrieval, and associative memory operations. Memristor-based analog CAMs enable analog-valued storage and parallel similarity search, but require accurate programming of memristor conductance states. Feedback-controlled and variation-aware programming circuits have been proposed to improve programming reliability in analog CAMs and associative memories \cite{yu2023analog, yu2024memristor}.

However, practical CIM and CAM implementations remain subject to constraints such as limited storage capacity, converter precision, and memory bandwidth. These limitations make the representation stored in memory a critical design consideration: efficient hardware utilization requires latent representations that are not only informative but also compact, structured, and suitable for parallel similarity search.
\begin{figure*}
\centering
    \includegraphics[scale=0.27]{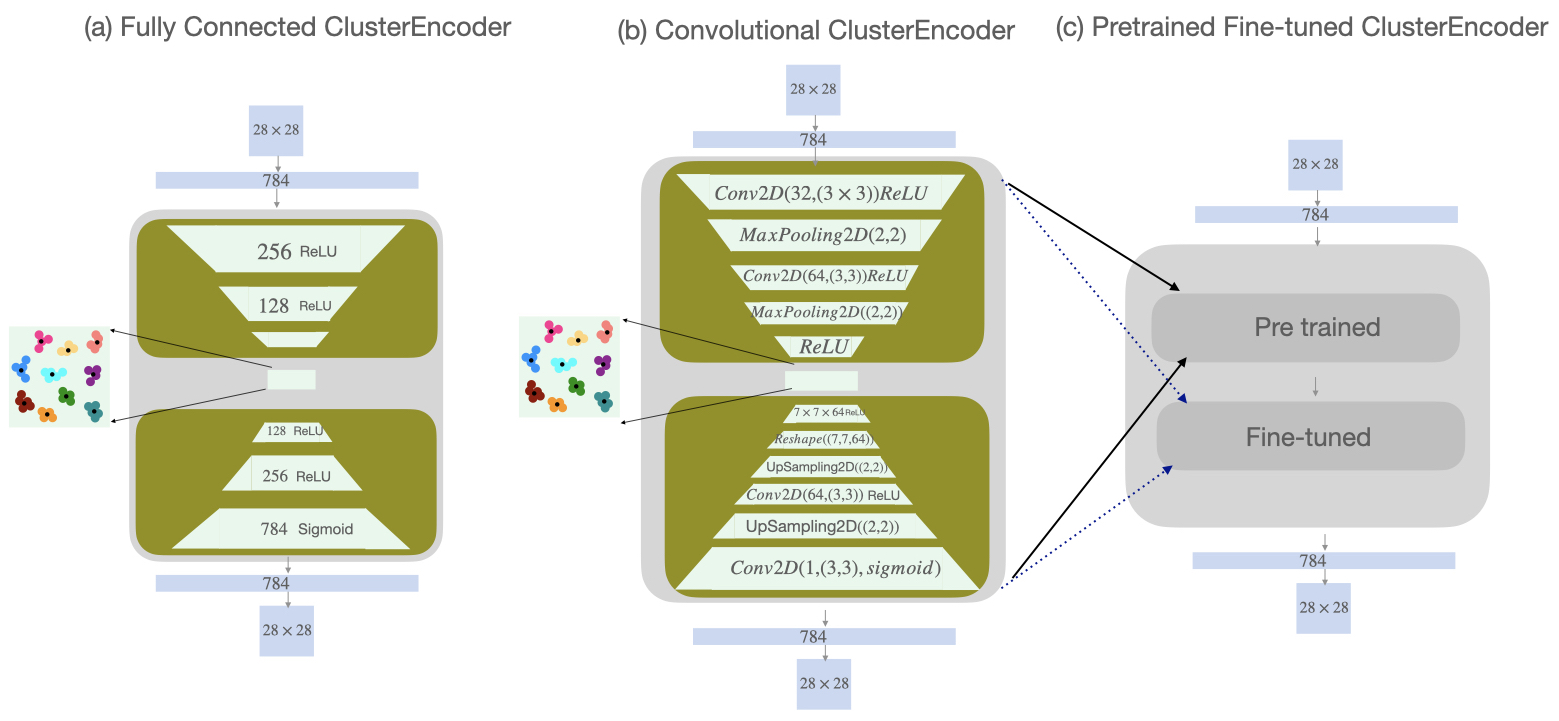}    
    \caption{Illustrative encoder architectures considered within the ClusterEncoder framework. (a) Fully connected autoencoder, (b) convolutional autoencoder, and (c) pretrained and fine-tuned feature extractor. Each architecture produces a latent representation that can subsequently be organized using a prototype-based clustering method.}
    \label{Fig2}
\end{figure*}

One approach to reducing the memory requirements of latent representations is to organize them around a finite set of representative prototypes.
Latent representations based on prototypes introduce an explicit structure into the latent space, potentially reducing storage requirements and simplifying similarity search while preserving the relationship between data samples. This organization is particularly attractive for CIM and associative-memory architectures, where comparisons against a limited set of representative vectors can be efficiently implemented in parallel. However, existing representation strategies involve an important trade-off between representational flexibility and hardware efficiency. Conventional autoencoders generate continuous latent embeddings that preserve fine-grained information and offer considerable representational flexibility, but may require substantial storage and memory bandwidth. In contrast, vector quantization (VQ) maps continuous embeddings to entries in a discrete codebook, enabling compact and efficient lookup. Nevertheless, hard quantization can discard intra-cluster variation and introduce quantization errors, potentially limiting the fidelity of the learned representations. Thus, an important research challenge is to obtain the memory efficiency and structural benefits of prototype-based representations without imposing the restrictive information loss associated with hard discretization. 

To address this challenge, we introduce \textit{ClusterEncoder}, a general framework for organizing continuous latent representations around a finite set of representative prototypes. The framework is intended to bridge conventional continuous representation learning and prototype-based abstraction: an encoder maps an input into a latent space, while a prototype-based organization captures the structure of the resulting representations. Importantly, the framework does not require every latent vector to be replaced by a single discrete codebook entry. Depending on the implementation, the relationship between latent representations and prototypes can instead be expressed through hard or soft assignments, thereby retaining different degrees of intra-cluster variation.

In this work, ClusterEncoder refers to this general representation framework rather than to one fixed encoder architecture or a single clustering algorithm. It can be considered alongside different encoder architectures, including fully connected, convolutional, and pretrained feature extractors, as illustrated in Fig.~\ref{Fig2}. The choice of encoder determines how the latent representation is learned, while the clustering method determines how the resulting latent space is organized around prototypes. This separation allows us to investigate the effects of representation learning and prototype-based clustering independently.

We also consider a variational realization of the framework, referred to as the Variational ClusterEncoder (VCE). In this setting, a variational autoencoder (VAE) provides a probabilistic latent representation, and a clustering model organizes the resulting latent embeddings into a finite set of groups. In the two-stage implementation evaluated in this work, the VAE is first trained using its reconstruction and KL-divergence objectives, after which a Gaussian Mixture Model (GMM) is fitted to the learned training embeddings. Thus, VAE+GMM represents an independent representation-learning and clustering implementation of the variational framework; the GMM is fitted after encoder training rather than being jointly learned as an internal prototype bank.

We additionally evaluate a Joint-VAE baseline, which incorporates a clustering objective directly into VAE training. This model is used to investigate whether joint optimization of representation learning and cluster assignments improves upon the two-stage VAE+GMM approach. We treat Joint-VAE as a comparative training strategy, rather than as an implementation of the two-stage VCE pipeline.

The main contributions of this work are summarized as follows:
\begin{itemize}
    \item We introduce \textit{ClusterEncoder}, a general framework for organizing continuous latent representations around a finite set of prototypes, connecting representation learning with prototype-based clustering while allowing intra-cluster variation to be retained.

    \item We investigate a variational realization of the framework, in which VAE-based latent representations are organized using probabilistic clustering. In particular, we evaluate a two-stage VAE+GMM implementation.

    \item We compare independent representation learning followed by GMM clustering against a Joint-VAE approach that incorporates a clustering objective during training, examining the effect of joint optimization on inductive clustering performance.

    \item We analyze the hardware implications of prototype-based latent organization for SRAM-based, compute-in-memory, and content-addressable memory architectures, using analytical models to estimate memory requirements, computational complexity, latency, and energy consumption.
\end{itemize}

Overall, this work establishes a connection between structured deep representation learning and memory-centric hardware design. By treating latent-space organization as both a learning objective and a hardware design consideration, ClusterEncoder provides a pathway toward more memory-efficient and scalable unsupervised learning systems.

\section{Method}
\subsection{Dataset and Preprocessing}

The experiments were conducted using the Modified National Institute of Standards and Technology (MNIST) handwritten digit dataset. MNIST consists of 70,000 grayscale images of handwritten digits from 0 to 9, with each image having a resolution of 28 × 28 pixels. The dataset provides 60,000 training images and 10,000 test images.

All pixel values were normalized to the range [0, 1] by dividing the original intensity values by 255. The original training set was further divided into a training subset containing 54,000 images and a validation subset containing 6,000 images. The 10,000 test images were kept separate and used exclusively for the final clustering evaluation.

Two input representations were considered. For the fully connected architecture, each image was flattened into a 784-dimensional vector. For the convolutional architecture, images retained their two-dimensional spatial structure and were represented as 28 × 28 × 1 tensors.

The digit labels were not used during representation learning, model optimization, or clustering. They were used only after clustering to evaluate the correspondence between the predicted clusters and the ground-truth digit classes.

\subsection{Variational Autoencoder Architectures}

Two Variational Autoencoder (VAE) architectures were implemented to learn low-dimensional latent representations of the MNIST images: a fully connected Dense-VAE and a convolutional CNN-VAE.

\subsection{Dense-VAE}

The Dense-VAE encoder consisted of two fully connected hidden layers with 256 and 128 units, respectively, using ReLU activation functions. The encoder produced two latent vectors: the mean vector and the log-variance vector, each with a dimensionality of 10.

A latent representation was obtained using the reparameterization trick:

\[
z = \mu + \exp(0.5\log\sigma^2)\odot\epsilon,
\]

where \(\mu\) and \(\log\sigma^2\) represent the latent mean and log-variance, respectively, and \(\epsilon\) is sampled from a standard normal distribution.

The decoder consisted of two fully connected hidden layers with 128 and 256 units, followed by a 784-unit output layer with sigmoid activation. The output was reshaped to reconstruct the original 28 × 28 image.

\subsubsection{CNN-VAE}

The CNN-VAE encoder used convolutional layers to extract spatial features from the input images. It consisted of a convolutional layer with 32 filters and a 3 × 3 kernel, followed by max-pooling, then a second convolutional layer with 64 filters and a 3 × 3 kernel, followed by another max-pooling operation. ReLU activation and same padding were used in both convolutional layers.

The resulting feature maps were flattened and passed to two separate fully connected layers to obtain the 10-dimensional latent mean and log-variance vectors. Latent sampling was performed using the same reparameterization trick as in the Dense-VAE.

The decoder mapped the latent vector through a fully connected layer to a 7 × 7 × 64 feature representation. Two upsampling operations, each followed by a convolutional layer, restored the spatial dimensions to 28 × 28. A final convolutional layer with sigmoid activation generated the reconstructed grayscale image.

\subsection{AE Objective Function and Pretraining}

Both VAE architectures were trained using a combination of reconstruction loss and Kullback–Leibler (KL) divergence:

\[
\mathcal{L}_{VAE}
=
\mathcal{L}_{rec}
+
\mathcal{L}_{KL}.
\]

The reconstruction loss was calculated using binary cross-entropy between the input image \(x\) and its reconstruction \(\hat{x}\), averaged and scaled by the number of image pixels:

\[
\mathcal{L}_{rec}
=
784\cdot
\operatorname{mean}
\left[
\operatorname{BCE}(x,\hat{x})
\right].
\]

The KL divergence regularized the approximate posterior distribution toward a standard normal prior:

\[
\mathcal{L}_{KL}
=
-\frac{1}{2}
\operatorname{mean}
\left[
1+\log\sigma^2-\mu^2-\exp(\log\sigma^2)
\right].
\]

The VAE models were pretrained for 20 epochs using the Adam optimizer and a batch size of 128. The resulting latent mean vectors, rather than sampled latent vectors, were used as deterministic representations for subsequent clustering.

\subsection{Two-Stage Variational Implementation: VAE + GMM}
This subsection describes the two-stage variational implementation evaluated in this work. First, a variational autoencoder (VAE) is trained independently to produce continuous latent representations. A Gaussian Mixture Model (GMM) is then fitted to the training embeddings to obtain probabilistic cluster assignments. The VAE provides the learned representation, while the GMM supplies the prototype-based probabilistic clustering model. The two components are therefore trained sequentially rather than as a single end-to-end architecture. We refer to this experimental pipeline as VAE+GMM throughout the paper.

To investigate the effect of jointly optimizing representation learning and clustering, two clustering approaches were compared. Both approaches used the same pretrained VAE architectures and latent dimensionality. The first approach followed a two-stage procedure, in which the VAE was trained independently and a Gaussian Mixture Model (GMM) was subsequently fitted to the learned latent representations. The second approach extended the pretrained VAE with a clustering objective, allowing representation learning and cluster assignment to be optimized jointly. This experimental design enabled a direct comparison between conventional post-training clustering and joint representation-clustering optimization.

The first clustering approach followed a two-stage procedure. Initially, the pretrained VAE encoder was used to transform the training images into 10-dimensional latent representations using the posterior mean:

\[
Z_{train} = \{\mu(x_i):x_i\in X_{train}\}.
\]

A Gaussian Mixture Model (GMM) with 10 components and full covariance matrices was then fitted to the training latent representations. The model used a fixed random state of 42 and a covariance regularization parameter of \(10^{-6}\).

After fitting, the GMM assigned cluster labels to the latent representations of the unseen test images:

\[
\hat{y}_{test}
=
\operatorname{GMM.predict}(Z_{test}).
\]

Importantly, the GMM was fitted exclusively on training embeddings. Test embeddings were used only for prediction, ensuring that the clustering evaluation followed an inductive rather than transductive protocol.

\subsection{Joint-VAE Clustering}
The second approach is a separate Joint-VAE baseline, in which the pretrained VAE is further optimized using an additional clustering objective. Unlike the two-stage VAE+GMM implementation, the clustering centers and the encoder representation are optimized together during this stage. This comparison allows us to evaluate whether joint representation and clustering optimization provides an advantage over fitting a probabilistic clustering model after representation learning.

Cluster centers were initialized by applying K-means to the training latent representations. K-means used 10 clusters, 20 initializations, and a seed-specific random state.

Soft cluster assignments were computed using the Student's t-distribution:

\[
q_{ij}
=
\frac{
(1+\|z_i-\mu_j\|^2)^{-1}
}{
\sum_k(1+\|z_i-\mu_k\|^2)^{-1}
},
\]

where \(z_i\) denotes the latent representation of sample \(i\), and \(\mu_j\) denotes the center of cluster \(j\).

A sharpened target distribution was constructed from the soft assignments:

\[
p_{ij}
=
\frac{
q_{ij}^{2}/\sum_i q_{ij}
}{
\sum_k(q_{ik}^{2}/\sum_i q_{ik})
}.
\]

The clustering objective was defined as the Kullback–Leibler divergence between the target distribution and the soft assignments:

\[
\mathcal{L}_{cluster}
=
\frac{1}{N}
\sum_i\sum_j
p_{ij}\log\frac{p_{ij}}{q_{ij}}.
\]

The complete Joint-VAE objective was:

\[
\mathcal{L}_{Joint}
=
\mathcal{L}_{rec}
+
\mathcal{L}_{KL}
+
\gamma\mathcal{L}_{cluster}.
\]

The clustering loss weight was fixed at \(\gamma=0.5\) for both architectures, based on earlier pilot experiments. The Joint-VAE models were trained for 20 additional epochs using the Adam optimizer and a batch size of 128.

To maintain consistency between target-distribution construction and optimization, both the soft assignments and the target distribution were calculated using the latent mean vectors. The target distribution was recalculated at the beginning of each epoch and held fixed during the minibatch updates within that epoch.

After training, the learned cluster centers and test-set latent mean vectors were used to calculate test-set soft assignments. Each test image was assigned to the cluster with the highest soft assignment probability.

\subsection{Experimental Protocol}

The experiments followed an inductive evaluation protocol. For each architecture and random seed, the VAE was pretrained using the 54,000-image training subset. The pretrained encoder was then used to obtain training and test latent representations.

For the two-stage approach, a GMM was fitted to the training embeddings and applied to the test embeddings. For Joint-VAE, K-means initialized the cluster centers using training embeddings, followed by joint optimization. The resulting model assigned clusters to the test embeddings using the learned centers.

Three random seeds were used to assess the variability of the results, and the reported standard deviations are across three seeds. The same seed was used for the corresponding GMM and Joint-VAE comparison within each architecture. The experiments therefore comprised 12 model evaluations: two architectures, two clustering approaches, and three random seeds.

\subsection{Evaluation Metrics}
 Clustering performance
was evaluated on the held-out test set using
Hungarian-matched clustering accuracy (ACC), normalized
mutual information (NMI), adjusted Rand index (ARI),
and adjusted mutual information (AMI). Test labels
were used only for the final evaluation.

Clustering accuracy was calculated after applying the Hungarian algorithm to find the optimal one-to-one mapping between predicted cluster labels and ground-truth digit labels. This step accounts for the arbitrary numbering of unsupervised cluster assignments.

NMI measures the normalized mutual information between the predicted clusters and the true labels. ARI measures pairwise agreement while correcting for chance. AMI extends mutual information by adjusting for agreement expected by chance.

All metrics were calculated on the held-out test set using the ground-truth digit labels only for evaluation. Results were reported as the mean and standard deviation across the three random seeds. Paired differences between Joint-VAE and VAE + GMM were also calculated for each seed to compare the two approaches under corresponding random initializations.

\begin{figure*}
    \includegraphics[scale=0.61]{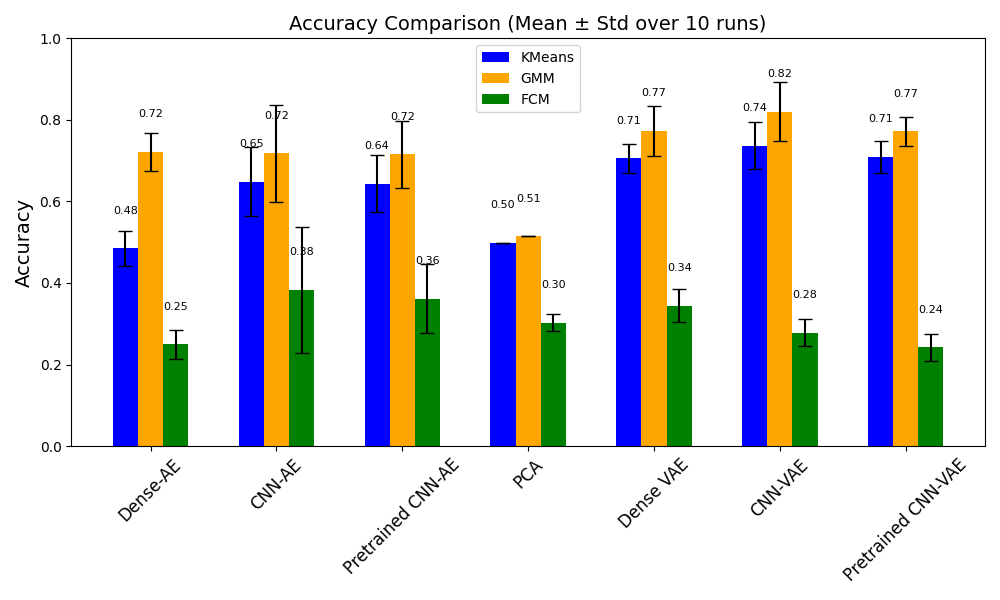}
    \caption{Comparison of clustering accuracy for different architectures and clustering algorithms on MNIST. The evaluated representations include fully connected, convolutional, and pretrained fine-tuned autoencoders, as well as PCA. The clustering algorithms are K-means, Gaussian Mixture Models (GMM), and Fuzzy C-means (FCM). The latent dimension is set to ten, and the pretrained network is trained on Fashion-MNIST.}
    \label{ACC}
\end{figure*}
\section{Results}  
We first conducted an exploratory comparison of encoder
architectures and clustering algorithms on MNIST. This
experiment was designed to identify promising representation
and clustering combinations; it is separate from the controlled
three-seed inductive comparison of VAE+GMM and Joint-VAE
reported in the following subsection. The two experiments use
different training protocols and are therefore interpreted
separately.
\subsection{Results on the MNIST Dataset}
\subsubsection{Comparison of Architectures and Clustering Algorithms}
The effect of latent-space dimensionality on clustering performance was investigated separately (see Appendix Fig.~\ref{VAE}). The results indicate that a latent dimension of approximately ten achieves the highest clustering accuracy; therefore, we use a latent dimension of ten in the subsequent MNIST experiments.

We evaluated different autoencoder architectures and dimensionality-reduction approaches to investigate their influence on the quality of the learned latent representations. Figure~\ref{ACC} compares fully connected autoencoders (Dense-AE), convolutional autoencoders (CNN-AE), and pretrained fine-tuned convolutional autoencoders. We also considered variational autoencoders, including Dense-VAE, CNN-VAE, and a pretrained CNN-VAE. Principal Component Analysis (PCA) was included as a classical dimensionality-reduction baseline.

For the pretrained convolutional models, the networks were initially trained on Fashion-MNIST and subsequently fine-tuned on MNIST. This transfer-learning strategy was investigated to determine whether features learned from a related image dataset could improve the organization of the latent space.

After extracting the latent representations, we applied three clustering algorithms: K-means, Gaussian Mixture Models (GMM), and Fuzzy C-means (FCM). FCM provides soft membership assignments, whereas K-means and GMM use their respective distance-based and probabilistic clustering formulations.

The models in this initial comparison were trained using the Adam optimizer with a batch size of 256 for 30 epochs, or fewer for pretraining and fine-tuning stages. Binary cross-entropy was used as the reconstruction objective. The training data were divided into training and validation subsets using an 80/20 split. To account for variability arising from random initialization, the reported clustering accuracy represents the mean and standard deviation over ten trials.

Figure~\ref{ACC} shows that the choice of both representation architecture and clustering algorithm influences the resulting clustering performance. Overall, GMM achieves the highest clustering accuracy for most of the evaluated autoencoder architectures, while K-means generally outperforms FCM. The comparison also indicates that variational autoencoders combined with GMM provide a strong combination for unsupervised clustering. These observations motivated the use of VAE representations and GMM clustering in the subsequent experiments.

The initial experiments demonstrate that competitive clustering performance can be obtained without incorporating an explicit clustering objective into the autoencoder training process. In particular, the results indicate that selecting a suitable representation architecture and clustering algorithm can have a substantial effect on the quality of the resulting clusters. This provides the motivation for the following experiment, which investigates whether jointly optimizing the representation and clustering objectives can further improve clustering performance.

\subsubsection{Comparison of Independent and Joint Representation Learning}
Following the initial architecture and clustering comparison, we conducted an additional experiment to investigate whether joint optimization of representation learning and clustering improves upon the two-stage variational implementation. We compare two approaches: (1) VAE+GMM, in which a VAE is trained independently and a GMM is subsequently fitted to its learned latent representations; and (2) Joint-VAE, in which the encoder representation and cluster assignments are optimized together using an additional clustering objective. The former evaluates independent representation learning followed by probabilistic prototype-based clustering, whereas the latter serves as a joint-training baseline.

Unlike the initial architecture comparison, this experiment follows an inductive evaluation protocol. The VAE is trained using the training portion of MNIST, and the GMM is fitted only to the training latent representations before being used to assign clusters to the held-out test representations. For Joint-VAE, the clustering centers are learned during joint training and are subsequently used to assign the test samples. The test labels are not used during training or clustering and are used only for the final evaluation.

We evaluated both Dense-VAE and CNN-VAE architectures using three random seeds. The latent dimension was set to ten, and the Joint-VAE clustering weight was fixed at $\gamma=0.5$ for both architectures. Performance was evaluated using clustering accuracy (ACC), normalized mutual information (NMI), adjusted Rand index (ARI), and adjusted mutual information (AMI). Table~\ref{tab:mnist_inductive_results} reports the mean and standard deviation across the three runs.

\begin{table*}[htbp]
\centering
\caption{Inductive clustering performance on MNIST (mean $\pm$ standard deviation across three seeds).}
\label{tab:mnist_inductive_results}
\begin{tabular}{llcccc}
\hline
\textbf{Architecture} & \textbf{Method} & \textbf{ACC} & \textbf{NMI} & \textbf{ARI} & \textbf{AMI} \\
\hline

Dense & Joint-VAE
& $0.743 \pm 0.033$
& $0.683 \pm 0.011$
& $0.597 \pm 0.022$
& $0.683 \pm 0.011$ \\

CNN & Joint-VAE
& $0.763 \pm 0.030$
& $0.676 \pm 0.009$
& $0.608 \pm 0.015$
& $0.675 \pm 0.009$ \\
\hline
\end{tabular}
\end{table*}

For the Dense architecture, VAE+GMM achieves higher mean performance than Joint-VAE across all four evaluation metrics. The mean ACC decreases from 0.8026 to 0.7432 when using joint training. The same trend is observed for NMI, ARI, and AMI, indicating that the independently trained VAE representation followed by GMM clustering provides better clustering quality under the evaluated settings.

A similar trend is observed for the CNN architecture. VAE+GMM achieves a mean ACC of 0.7933, compared with 0.7627 for Joint-VAE. It also obtains higher mean NMI, ARI, and AMI. Thus, although joint optimization incorporates clustering information directly into representation learning, it does not improve the evaluated clustering metrics in this experiment.

The results are consistent in direction across all three random seeds for both architectures. However, the number of runs is limited, and the observed differences should therefore be interpreted as empirical findings under the selected experimental settings rather than as evidence of universal superiority of one training strategy.

Taken together, the two MNIST experiments provide complementary findings. The initial comparison identifies effective combinations of representation architectures and clustering algorithms, with VAE+GMM emerging as a strong approach. The subsequent inductive experiment examines whether adding a clustering objective during VAE training improves upon this approach. Under the settings evaluated here, Joint-VAE does not outperform the independently trained VAE followed by GMM clustering. This suggests that explicitly optimizing a clustering objective during representation learning does not necessarily lead to better clustering performance than applying a suitable probabilistic clustering algorithm to a pretrained latent space.
These experiments evaluate different aspects of the framework: the initial comparison examines the interaction between encoder architecture and clustering algorithm, whereas the inductive comparison evaluates two alternative ways of combining variational representation learning with clustering.

\subsection{ClusterEncoder for the STL-10 dataset}
We evaluate the effectiveness of various autoencoder-based representations for clustering on the STL-10 dataset \cite{coates2011analysis}. 
This dataset is based on the CIFAR-10 but introduces key modifications. Notably, it provides significantly fewer labeled training examples per class while including a large set of unlabeled images to facilitate model pretraining before supervised learning.
We implement fully connected and convolutional autoencoders, as well as their variational counterparts (VAEs), including a pretraining strategy using CIFAR-10 to initialize the convolutional VAE. Each model is trained to encode the input images into a low-dimensional latent vector. 

In the STL-10 experiments, we investigate the broader ClusterEncoder perspective by examining how different feature representations and encoder architectures affect subsequent clustering. The evaluated autoencoders, pretrained feature extractors, and self-supervised representation-learning methods are treated as alternative ways of constructing the latent representation. K-means, GMM, and FCM are then applied to these representations to assess the resulting cluster structure. Accordingly, these experiments provide a comparative evaluation of representation-learning and clustering combinations rather than a claim that every evaluated model implements an identical end-to-end ClusterEncoder architecture.

To explore the potential of obtaining even higher accuracy of clustering, in addition to the operation in the row data space, we evaluate the clustering performance of latent representations derived from deep features of the STL-10 dataset using two approaches: Histogram of Oriented Gradients (HOG) features and using ResNet.
Moreover, we employ three embedding techniques—Barlow Twins with supervised fine-tuning, a traditional autoencoder, and PCA—as representation learners. 

To assess the structure and separability of the resulting latent spaces, we apply K-Means, GMM, and FCM clustering. 
To ensure robustness, we repeat the entire pipeline ten times and report the mean and standard deviation of clustering performance. 
The comprehensive evaluation highlights the impact of model architecture, latent space expressiveness, and pertaining on the quality of unsupervised clustering. 

To evaluate the effectiveness of different representation-learning paradigms for clustering, we compare ClusterEncoder against a diverse set of autoencoder-based and self-supervised learning methods. The evaluated models include disentanglement-based approaches ($\beta$-VAE \cite{higgins2017beta}), metric-learning approaches (Triplet Autoencoder), contrastive learning methods (Contrastive Autoencoder and SimCL-AE \cite{chen2020simple}), and redundancy-reduction methods based on Barlow Twins \cite{zbontar2021barlow}. In addition to the original Barlow Twins formulation, we investigate two variants: Normalized Barlow Twins (N-Barlow), which incorporates instance normalization prior to projection, and Supervised Barlow Twins (BT-sch), which further fine-tunes the encoder using a classification objective to improve class separability. Classical feature extraction and dimensionality reduction techniques, namely HOG and PCA, are included as baselines. This selection enables a systematic comparison across disentangled, metric-based, contrastive, and redundancy-reduction representation learning frameworks, highlighting their impact on clustering performance.

\begin{figure*}
    \centering
    \includegraphics[width=0.73\linewidth]{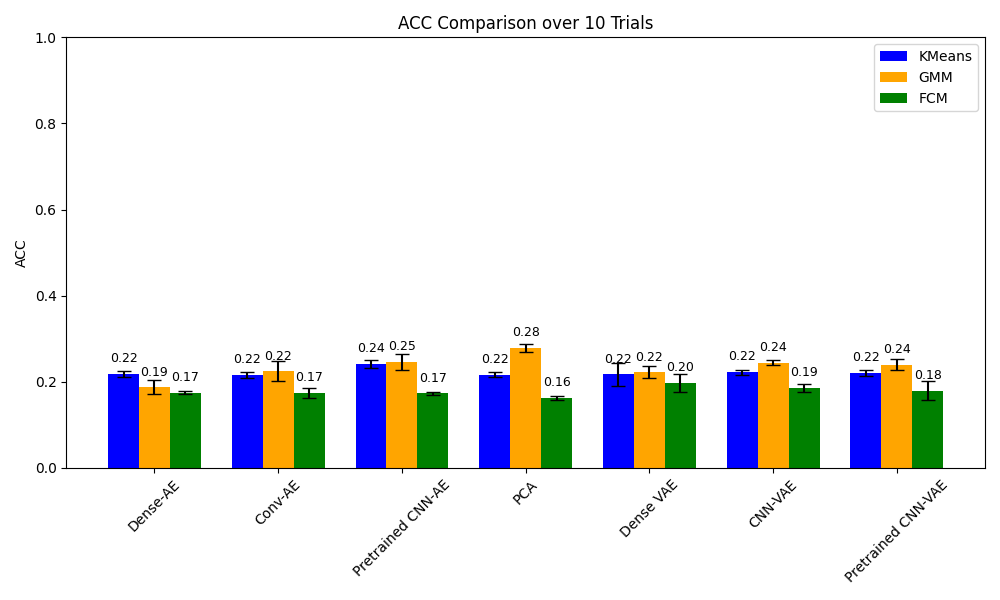}\\
    \includegraphics[width=0.81\linewidth]{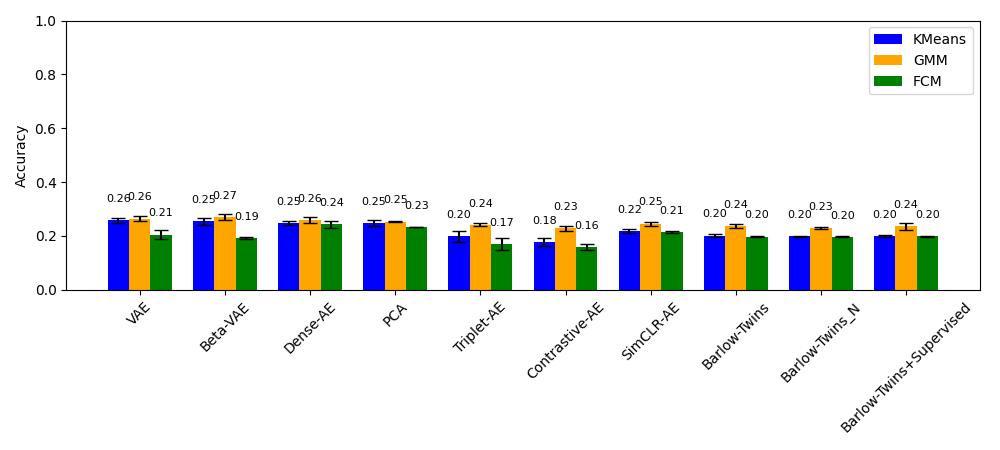}
    \includegraphics[width=0.57\linewidth]{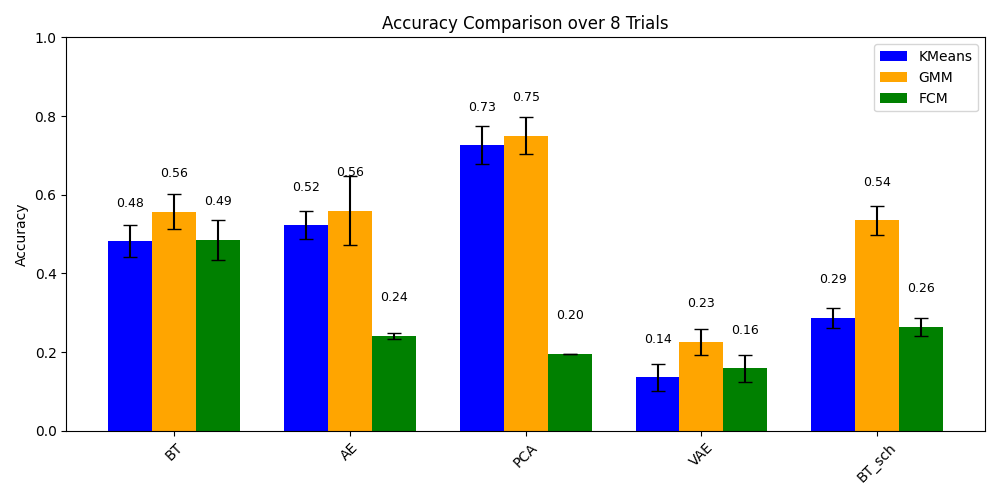}\\
    \includegraphics[width=0.57\linewidth]{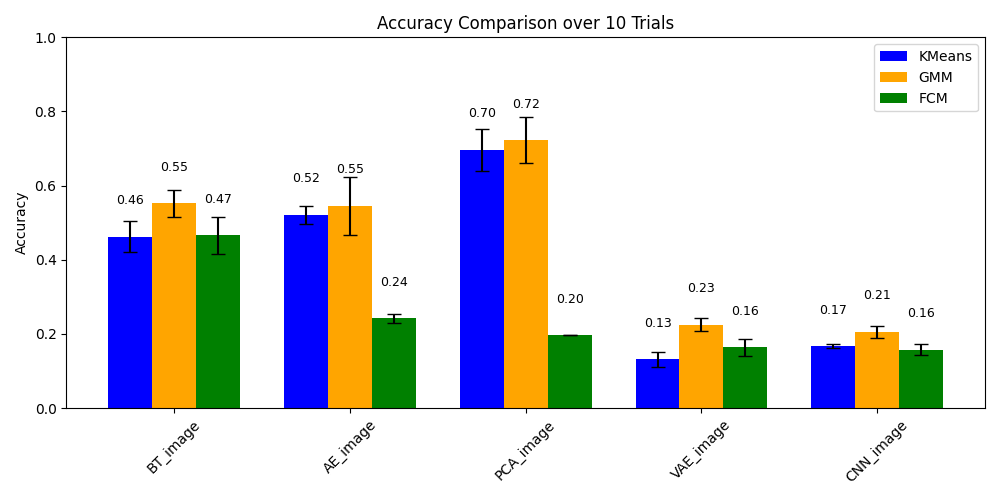}
    \caption{Clustering accuracy for STL-10 dataset. Upper plot without feature extraction. Second plot: HOG feature extraction, and the lower plots: ResNet feature extraction, and row images. 
    }
    \label{STL}
\end{figure*}

Figure \ref{STL} shows different feature extraction methods combined with different autoencoder architectures and clustering methods. 
Since the baseline and HOG feature extraction approach do not achieve high accuracy, we use ResNet in two pipelines:
The first pipeline exclusively leverages high-level visual features extracted from a pretrained ResNet-50 model, serving as a deep feature baseline. In contrast, the second pipeline incorporates both these ResNet-derived features and raw image inputs, enabling the evaluation of models trained directly on pixel data—most notably a custom CNN-based feature extractor. This dual approach allows us to compare the performance of feature learning methods across both pretrained and image-level representations, providing deeper insight into the role of input modality in unsupervised clustering performance.

For the STL-10 dataset, HOG-based feature extraction offers minimal improvement in clustering performance. In contrast, using a pretrained ResNet as a feature extractor significantly enhances accuracy for both standard autoencoders and when combined with the Barlow Twins method. 
While PCA yields strong results for K-means and GMM, the combination of Barlow-Twins with FCM achieves higher accuracy than when PCA is combined with FCM or a simple autoencoder is combined with FCM. This suggests that the self-supervised learning in the Barlow-Twins approach, which tries to minimize the redundancy between the components of the embedding vectors, is a complementary fit to the statistical nature of FCM. 
\begin{table*}[]
    \centering
    \begin{tabular}{c|c|c|c}
        Method                     & MNIST& STL-10k-HOG & STL-10k-ResNet\\
        \hline
        k-means                                    & 53.49\%       & 28.39\% &\\
        LDMGI~\cite{yang2010image}                 & 84.09\%       & 33.08\% &\\
        SEC~\cite{nie2011spectral}                 & 80.37\%       & 30.75\% &\\
        DEC w/o backprop~\cite{xie2016unsupervised}& 79.82\%       & 34.06\% &\\
        DEC ~\cite{xie2016unsupervised}            & 84.30\%       & 35.90\% &\\
        \hline
        PCA+Clustering                             &51\%           &25\%~    &\textbf{75\%}\\
        CNN + VAE + GMM               & \textbf{86\%} & 28\%    & 23\%\\
       CNN+AE+GMM                              &72\%           &26\%~    &\textbf{56\%}\\
    \end{tabular}
    \caption{Comparison of clustering accuracy to other approaches. }
    \label{T1}
\end{table*}

As shown in Table~\ref{T1}, the proposed approaches achieve
competitive clustering accuracy on MNIST and STL-10.
On MNIST, the Variational ClusterEncoder obtains the highest
accuracy among the methods listed. On STL-10, the results
vary depending on the feature representation: PCA combined
with clustering achieves the highest accuracy with ResNet
features, whereas the proposed ClusterEncoder obtains
different performance across the HOG and ResNet settings.
These results highlight the influence of the latent
representation and feature extraction method on clustering
performance.

\section{Hardware-Aware Analysis}
In addition to evaluating representation and clustering performance, we analyze the hardware implications of prototype-based latent organization. The analysis considers the storage of prototype banks and the vector--prototype comparisons required for cluster assignment. These operations are examined in the context of conventional SRAM-based accelerators, compute-in-memory (CIM) architectures, and content-addressable memory (CAM) systems, including differential CAM (diff-CAM). The resulting memory, computational complexity, latency, and energy values are analytical estimates based on representative hardware assumptions; they are not measurements from a fabricated ClusterEncoder accelerator.

\subsubsection{Memory complexity and representation} 
Let $N$ denote the number of input samples, $d$ the latent dimensionality, and $K$ the number of prototypes or clusters.

In conventional autoencoders (AEs) and variational autoencoders (VAEs), each input sample is represented by a continuous latent vector $z\in \mathbb{R}^d$. Storing the latent representations of the complete dataset therefore requires memory proportional to 
\begin{equation}
    \mathcal{M}_{\mathrm{cont}}=\mathcal{O}(Nd).
\end{equation}
Prototype-based methods introduce a bank of $K$ representative latent vectors. Storing this prototype bank requires 
\begin{equation}
    \mathcal{M}_{\mathrm{proto}}=\mathcal{O}(Kd).
\end{equation}
The memory required for cluster assignment depends on the assignment strategy. In hard assignment methods, each sample is represented by the index of its closest prototype. The corresponding storage requirement is
\begin{equation}
    \mathcal{M}_{\mathrm{hard}}
=N\lceil\log_2 K\rceil
\quad \text{bits}.
\end{equation}
This representation is considerably more compact than storing a continuous latent vector for every sample when $K$ is substantially smaller than the number of possible latent representations.

Soft-assignment methods retain a degree of membership in multiple prototypes. In a soft-assignment implementation of the ClusterEncoder framework, the prototype bank can be accompanied by assignment coefficients that represent the membership of each sample across multiple prototypes. The resulting memory requirement can be expressed as 

\begin{equation}
\mathcal{M}_{\mathrm{proto}} = Kdb_p
\end{equation}

\begin{equation}
\mathcal{M}_{\mathrm{hard}}
= N\lceil\log_2 K\rceil
\quad \text{bits}
\end{equation}

\begin{equation}
\mathcal{M}_{\mathrm{soft}}
= Kdb_p + NKb_s
\quad \text{bits}
\end{equation}

where $b_p$ is prototype precision in bits and $b_s$ is the  assignment-coefficient precision in bits. The first term corresponds to prototype storage, while the second represents the assignment matrix.

Unlike hard assignment, soft assignments preserve information about the relationship between a sample and multiple prototypes. Their storage cost, however, depends on the number of prototypes and the precision used for the assignment coefficients. 
Consequently, the memory advantage of soft prototype representations depends on the relationship between $N$, $K$, and $d$, as well as the selected numerical precision.

For Gaussian mixture models (GMMs), the memory requirement also includes mixture weights and covariance parameters. A diagonal-covariance GMM requires $\mathcal{O}(Kd)$ covariance storage, whereas a full-covariance GMM requires $\mathcal{O}(Kd^2)$ storage. Including the component means and mixture weights, the total parameter storage is $\mathcal{O}(Kd)$ for diagonal covariance and $\mathcal{O}(Kd^2)$ for full covariance. These terms are additional to the encoder parameters and any stored sample-level assignments.

\subsubsection{Computational Complexity and hardware mapping}
Following feature extraction, distance-based prototype assignment requires comparing each latent representation with the $K$ available prototypes. For a latent dimensionality of $d$, the computational complexity per sample is
\begin{equation}
    \mathcal{O}(Kd)
\end{equation}
operation per sample. 

For prototype-based methods, including K-means and vector quantization, this operation involves evaluating the distance between a latent vector and the available prototypes. Within the ClusterEncoder framework, the specific assignment operation depends on the selected clustering implementation.

The computational complexity of GMM-based assignment depends on the covariance model. Diagonal covariance matrices permit element-wise likelihood calculations with complexity proportional to $\mathcal{O}(Kd)$. Full covariance matrices require Mahalanobis-distance evaluations, resulting in a higher computational cost that scales approximately as $\mathcal{O}(Kd^2)$ 

The structure of these operations provides opportunities for hardware acceleration. Euclidean distance and cosine-similarity calculations can be expressed through multiply--accumulate (MAC) operations and therefore map naturally onto digital MAC arrays and CIM crossbar architectures. In these architectures, vector--prototype comparisons can be performed directly within the memory array, reducing the need to transfer prototype data repeatedly between memory and processing units.

An alternative is to use Manhattan distance, particularly in CAM-based implementations  \cite{ameli2025associative}. The Manhattan distance between a latent vector $z$ and prototype $mu_k$ is defined as 
\begin{equation}
D_{\mathrm{L1}}(z,\mu_k)=\sum_{i=1}^{d}|z_i-\mu_{k,i}|.
\end{equation}
Unlike Euclidean distance, this formulation does not require multiplication or squaring operations. It relies on subtraction, absolute-value computation, and accumulation, making it suitable for associative-memory architectures. In particular, diff-CAM implementations can perform similarity evaluation using differential match-line sensing. Such architectures are designed to improve sensing robustness in the presence of device mismatch, process variations, and analog noise. 

The assignment mechanism also influences the amount of post-processing required. Hard-assignment methods select the best-matching prototype after similarity evaluation. Soft-assignment approaches,including ClusterEncoder, require additional normalization and probability calculations to obtain membership coefficients. These operations include additional computational overhead, but preserve information about the relationships between samples and multiple prototypes.

\subsubsection{Latency and energy models}
\subsection{Inference latency}
Inference latency depends on the number of operations, the available hardware parallelism, and the overhead associated with memory access and data conversion. A general approximation is 
\begin{equation}
    T\propto
\frac{\mathrm{MACs}}{\mathrm{Parallelism}}.
\end{equation}
For conventional digital implementations, prototype assignment requires approximately $Kd$ operations per sample. Its latency can therefore be expressed as
\begin{equation}
    T_{\mathrm{digital}}
\propto Kd,T_{\mathrm{MAC}},
\end{equation}
where $T_{\mathrm{MAC}}$ denotes the latency of a digital MAC operation.

In contrast, CIM architectures perform vector-prototype comparisons directly within memory arrays. The overall latency can be decomposed into world-line activation and analog accumulation, ADC conversion, and post-processing:
\begin{equation}
    T_{\mathrm{total}}
=T_{\mathrm{WL}}+T_{\mathrm{ADC}}+T_{\mathrm{post}},
\end{equation}

where $T_{\mathrm{WL}}$, $T_{\mathrm{ADC}}$, and $T_{\mathrm{post}}$ represent the corresponding latency contributions.

Because analog operations can be executed in parallel across memory rows, the computation stage can exploit substantial parallelism. Under the assumed architecture, the latency can be approximated as
\begin{equation}
    T_{\mathrm{total}}
    \approx T_{\mathrm{const}}
    + N_{\mathrm{ADC}} T_{\mathrm{ADC}},
\end{equation}
where $T_{\mathrm{const}}$ represents the combined latency of word-line activation, analog accumulation, and post-processing. Here, the term $K T_{\mathrm{ADC}}$ assumes that each prototype comparison
requires one ADC conversion. Under this assumption,
$N_{\mathrm{ADC}}=K$, and the conversion latency increases linearly
with the number of prototypes. If multiple comparisons share an ADC,
however, the number of required conversion cycles depends on the
available ADC parallelism and sharing strategy. Thus, the linear
relationship represents a specific architectural assumption rather
than a general property of CIM architectures.

\subsubsection{Energy consumption}
The total inference energy is modeled as the sum of computation, memory access, and conversion energy:
\begin{equation}
    E_{\mathrm{total}}
=E_{\mathrm{compute}}
+E_{\mathrm{memory}}
+E_{\mathrm{conversion}}.
\end{equation}
For conventional digital implementations, computation energy depends on the number of MAC operations and the energy consumed by each operation. For prototype assignment, a simplified model is 
\begin{equation}
    E_{\mathrm{digital}}
\approx  KdE_{\mathrm{MAC}}^{\mathrm{digital}},
\end{equation}
where $E_{\mathrm{MAC}}^{\mathrm{digital}}$ denotes the energy of a digital MAC operation. 

In CIM architectures, vector-prototype comparisons are performed within the memory array. The corresponding energy can be approximated by
\begin{equation}
    E_{\mathrm{CIM}}
    = E_{\mathrm{array}}
    + N_{\mathrm{ADC}} E_{\mathrm{ADC}}
    + E_{\mathrm{periph}},
\end{equation}
where $E_{\mathrm{array}}$ denotes the energy consumed by the
in-memory computation, $N_{\mathrm{ADC}}$ is the number of ADC
conversions required to produce the prototype similarity scores,
and $E_{\mathrm{ADC}}$ is the energy per conversion.
The number of conversions depends on the memory-array organization,
the degree of parallelism, and the readout strategy. Finally,
$E_{\mathrm{periph}}$ accounts for peripheral circuitry, including
control logic, assignment normalization, and communication overhead.
Since no specific CIM array organization is assumed in this analysis, this expression is intended as an architecture-dependent energy model rather than a universal model of CIM inference.

The energy advantage of CIM is associated not only with the computation itself but also with the reduced data movement. Memory-access energy can be significant, particularly when data must be transferred between external memory and the processing unit. Prototype banks can instead be stored locally within accelerator memory or CIM arrays, reducing repeated memory transfers. Since memory-access energy depends on the amount of data transferred, reducing the representation size can contribute to lower overall inference energy. 

Representative energy assumptions used in the analysis include an 8-bit MAC energy of 
\begin{equation}
    E_{\mathrm{MAC}}\in[0.2,0.5]~\mathrm{pJ},
\end{equation}
SRAM access energy of
\begin{equation}
    E_{\mathrm{SRAM}}\in[5,20]~\mathrm{pJ},
\end{equation}
and DRAM access energy of
\begin{equation}
    E_{\mathrm{DRAM}}\in[200,1000]~\mathrm{pJ}.
\end{equation}
The ADC energy is assumed to increase with converter resolution, following the approximate relationship
\begin{equation}
    E_{\mathrm{ADC}}\propto 2^b,
\end{equation}
where $b$ denotes ADC precision. These values are used as representative assumptions in the analytical estimates rather than as measurements from a fabricated implementation.

\subsection{Hardware evaluation}
To examine the hardware implications of prototype-based assignment, we consider a representative configuration with latent dimensionality $d=128$, $K=64$ prototypes, and $N=10^4$ samples. Prototype values are represented using 8-bit precision, and ADC resolutions of 6 and 8 bits are considered.

\subsubsection{Encoder architectures and memory footprint}
This subsection estimates the parameter-storage requirements
of the encoder architectures. These estimates concern model
storage and do not represent the energy or latency of the
subsequent prototype-assignment stage.

The fully connected autoencoder (FCAE) uses architecture 
\begin{equation}
    784\rightarrow512\rightarrow256\rightarrow128
\rightarrow256\rightarrow512\rightarrow784.
\end{equation}
It contains approximately $1.1\times10^6$ parameters, corresponding to approximately $1.1~\mathrm{MB}$ of parameter storage.

The convolutional autoencoder (CAE) uses a a compact convolutional encoder-decoder architecture with a latent dimensionality of $128$. It contains approximately $2\times10^5$ parameters corresponding to approximately $200~\mathrm{KB}$ of parameter storage. 

The pretrained autoencoder (PT-AE) employs a pretrained feature-extraction backbone followed by a lightweight decoder. Its parameter count is approximately $5\times10^6)$, corresponding to approximately $5~\mathrm{MB}$ of parameter storage.

These architectures provide different trade-offs between parameter storage, activation memory, and computational requirements. The prototype-assignment stage is considered separately from the encoder computation because its hardware mapping depends primarily on the latent dimensionality and number of prototypes.

\subsubsection{CAM-based energy and area estimation}
To provide a consistent basis for comparison, we use the same assumed energy per query--prototype comparison for K-means, Fuzzy C-means (FCM), and Gaussian Mixture Models (GMM). Let $E_{\mathrm{match}}$ denote the assumed energy required for one comparison between a query vector and a stored prototype. The energy for evaluating one query against all $K$ prototypes is estimated as

\[
E_{\mathrm{point}} = K E_{\mathrm{match}}.
\]

For $N$ query vectors, the total matching energy is therefore

\[
E_{\mathrm{total}} = NK E_{\mathrm{match}}.
\]

This simplified model accounts only for prototype matching and does not separately model the additional computations required for FCM membership updates or GMM likelihood evaluation. In particular, GMM may require additional computations depending on its covariance model. Consequently, the estimates should be interpreted as a comparison of the prototype-matching component rather than the complete energy consumption of the three clustering algorithms. A complete algorithm-level energy comparison would require an explicit hardware mapping and energy characterization of these additional operations.

\subsubsection{SRAM-based energy estimation}
Assuming an energy cost of $10$--$20~\mathrm{pJ}$ per MAC,
the estimated energy for distance computation is
approximately $0.8$--$1.6~\mathrm{mJ}$ per clustering
iteration. This estimate covers the vector--prototype
distance calculations only; additional operations
required by FCM and GMM are not included.

For illustration, we consider a 6-bit ADC scenario in which the assumed matching energy is 25\% lower than in the 8-bit scenario:

\[
E_{\mathrm{match},6b}=0.75E_{\mathrm{match},8b}.
\]

This factor is an illustrative architectural assumption rather than a universal relationship between ADC resolution and energy consumption. The corresponding total matching-energy estimates can be obtained by substituting the assumed matching energy into $E_{\mathrm{total}}=NK E_{\mathrm{match}}$. Actual ADC energy depends on the converter architecture, sampling rate, resolution, and implementation technology.

\subsubsection{Impact of ADC precision}
ADC precision affects the energy consumption and numerical accuracy of analog hardware implementations. Lower ADC resolution can reduce conversion energy and hardware complexity, whereas higher resolution provides a more precise representation of analog computation results.

For the CAM-based estimates, we consider an illustrative 6-bit ADC scenario in which the assumed matching energy is 25\% lower than in the 8-bit scenario:

\[
E_{\mathrm{match},6b}=0.75E_{\mathrm{match},8b}.
\]

This factor is an illustrative architectural assumption rather than a universal relationship between ADC resolution and energy consumption. The corresponding total matching energy can be estimated using

\[
E_{\mathrm{total}}=NK E_{\mathrm{match}}.
\]

Actual ADC energy depends on the converter architecture, sampling rate, resolution, and implementation technology. Furthermore, the clustering experiments in this work do not directly evaluate the effect of ADC quantization on cluster assignments. Therefore, the assumed reduction in matching energy should not be interpreted as evidence that lower ADC precision preserves clustering accuracy.

The choice of ADC resolution represents a potential trade-off between energy consumption and numerical precision. Evaluating its effect on clustering fidelity requires additional experiments using quantized latent representations and prototype parameters.

\subsubsection{Comparative hardware estimates}

The estimates indicate that CAM-based prototype matching can substantially reduce the energy associated with clustering compared with explicit MAC-based computation in SRAM. For the considered assumptions, the estimated CAM energy is in the microjoule range, whereas the SRAM-based energy is in the millijoule range. The estimated CAM storage area also increases when additional GMM covariance information must be represented.

These comparisons should be interpreted as model-based estimates under the stated assumptions. Actual implementation results depend on circuit design, memory technology, peripheral circuitry, ADC architecture, and the degree of parallelism available in the accelerator.

\section{Conclusion}
Our MNIST experiments show that clustering performance depends on the interaction between the encoder architecture and the clustering algorithm. In the
initial exploratory architecture comparison, variational representations combined with GMM clustering provide competitive clustering performance among the evaluated approaches. In the separate three-seed inductive comparison, Dense-VAE+GMM achieves
the highest mean performance across ACC, NMI, ARI, and AMI. Furthermore, VAE+GMM outperforms Joint-VAE for both the dense and convolutional encoder architectures across all four metrics. These findings suggest that the choice of clustering method and its
interaction with the learned latent representation are important determinants of clustering quality.

On STL-10, the relative performance depends on the
feature representation. In particular, PCA combined
with ResNet features achieves the strongest result
among the compared approaches in that setting.
This indicates that the effectiveness of a
dimensionality-reduction or clustering method depends
on the representation supplied to it.

Comparing the performance of clustering algorithms, in almost all cases, the GMM achieves the highest accuracy compared to K-means and fuzzy C-means clustering. This suggests that the latent distribution is better captured by such a distribution rather than a discrete approach, such as K-means.

The MNIST comparison suggests that, under the evaluated settings, incorporating a clustering loss during VAE training is not necessary to obtain strong clustering performance. The independently trained VAE followed by GMM clustering outperformed the Joint-VAE baseline across the four reported metrics for both encoder architectures. This result highlights the importance of selecting a clustering method compatible with the learned representation, although it does not establish that independent training is universally preferable to joint optimization.

For in-memory computing, we presented a unified analysis of memory, energy, and latency trade-offs across fully connected, convolutional, and pretrained autoencoder architectures under low-bit quantization constraints. The study highlights that activation memory and data movement dominate system cost, particularly for high-capacity pretrained models.

ClusterEncoder is intended as a general framework for organizing continuous latent representations around prototypes, rather than as a single fixed encoder architecture. Its formulation provides a common perspective for studying continuous embeddings, probabilistic clustering, and discrete prototype-based representations. The experiments in this work investigate selected realizations of this framework, including autoencoder-based representations followed by clustering and a variational implementation using VAE+GMM. The Joint-VAE experiment provides a separate baseline for assessing the effect of incorporating a clustering objective directly into representation learning. This distinction is important when interpreting the results: the experiments demonstrate the performance of the evaluated representation and clustering pipelines, while the broader framework motivates further investigation of alternative prototype-based implementations.

The analytical hardware discussion suggests different
potential cost drivers across the evaluated encoder
architectures. Fully connected autoencoders involve
dense matrix operations, whereas convolutional
autoencoders require storage and movement of
intermediate feature maps. Pretrained autoencoders
may also incur substantial parameter-storage and
activation-memory requirements due to their larger
feature-extraction backbones. These observations
are based on the architectural configurations and
memory estimates considered in this work; they
should not be interpreted as measured hardware
bottlenecks or as a complete system-level performance
evaluation.

\bibliographystyle{IEEEtran}
\bibliography{interactnlmsample01}

\section{Appendix}
\begin{figure*}
\centering
	\includegraphics[scale=0.3]{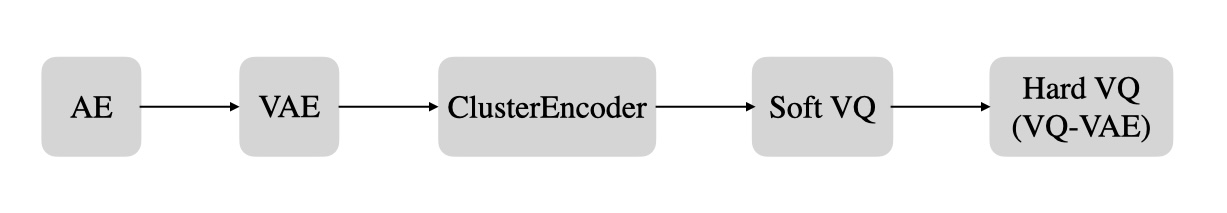}
	\caption{ClusterEncoder bridges continuous latent representations and discrete vector-quantized representations by enforcing structured grouping without collapsing intra-cluster variation.}
	\label{Fig1}
\end{figure*}
\subsection{Summary of complexity}
For reference, Table~\ref{tab:complexity_summary} compares the
memory requirements, inference complexity, and assignment
characteristics of the latent representation and clustering
methods considered in this work. The table provides a
high-level complexity overview; the hardware-specific
implications are discussed in the following sections.
\begin{table*}[t]
\centering
\caption{Summary of memory complexity, computational complexity, and representation characteristics of the considered latent representation and clustering methods. Here, $d$ denotes the input dimensionality, $h$ the latent dimensionality, and $K$ the number of prototypes or clusters.}
\label{tab:complexity_summary}
\renewcommand{\arraystretch}{1.15}
\scriptsize
\begin{tabular}{|p{2.6cm}|p{3cm}|p{1.25cm}|p{1.25cm}|p{2.2cm}|p{5.4cm}|}
\hline
\textbf{Method} & \textbf{Representation Type} & \textbf{Memory Complexity} & \textbf{Inference Complexity} & \textbf{Assignment Type} & \textbf{Key Characteristics} \\
\hline

Autoencoder (AE) 
& Continuous latent vector $z\in\mathbb{R}^h$ 
& $\mathcal{O}(h)$ 
& $\mathcal{O}(dh)$ 
& None 
& Compact continuous embeddings optimized for reconstruction. \\
\hline

Variational Autoencoder (VAE) 
& Probabilistic latent distribution 
& $\mathcal{O}(h)$ 
& $\mathcal{O}(dh)$ 
& Probabilistic sampling 
& Uncertainty-aware latent representation with generative capability. \\
\hline

K-means 
& Prototype-based clustering 
& $\mathcal{O}(Kh)$ 
& $\mathcal{O}(Kh)$ 
& Hard assignment 
& Efficient nearest-centroid clustering with discrete prototype association. \\
\hline

GMM (Diagonal) 
& Probabilistic prototype model 
& $\mathcal{O}(Kh)$ 
& $\mathcal{O}(Kh)$ 
& Soft probabilistic 
& Models uncertainty and intra-cluster variation efficiently. \\
\hline

GMM (Full) 
& Probabilistic prototype model 
& $\mathcal{O}(Kh^2)$ 
& $\mathcal{O}(Kh^2)$ 
& Soft probabilistic 
& Higher representational expressiveness with increased computational cost. \\
\hline

Fuzzy C-means (FCM) 
& Soft prototype clustering 
& $\mathcal{O}(Kh)$ 
& $\mathcal{O}(Kh)$ 
& Soft fuzzy assignment 
& Smooth memberships with entropy-like regularization. \\
\hline

ClusterEncoder 
& Continuous clustered latent representation 
& $\mathcal{O}(Kh)$ 
& $\mathcal{O}(Kh)$ + norm. 
& Hard or soft, depending on implementation
& Organizes learned latent representations through prototype-based clustering. \\
\hline

VQ-ClusterEncoder 
& Discrete prototype representation 
& $\mathcal{O}(Kh)$ + codebook 
& $\mathcal{O}(Kh)$ 
& Hard nearest-prototype 
& Latent compression through discrete codebook indexing. \\
\hline

Hard Vector Quantization 
& Discrete latent codes 
& $\mathcal{O}(Kh)$ 
& $\mathcal{O}(Kh)$ 
& Hard assignment 
& Efficient lookup-based inference and memory compression. \\
\hline
\end{tabular}
\end{table*}

By considering compact prototype storage and parallel vector--prototype comparisons, the ClusterEncoder framework provides a basis for exploring trade-offs among representation quality, memory footprint, computational cost, and hardware efficiency.

As summarized in Table~\ref{tab:complexity_summary},
prototype-based methods such as K-means and ClusterEncoder
generally scale linearly with the number of prototypes and
latent dimensionality. Diagonal-covariance GMMs retain this
linear scaling, whereas full-covariance GMMs introduce
quadratic dependence on the latent dimensionality due to
the evaluation of full covariance matrices.

\section{Experimental Setup}
To evaluate the hardware implications of prototype-based latent representations, we consider a representative large-scale clustering configuration motivated by edge-AI and CIM deployment scenarios. Unless otherwise stated, the latent dimensionality is set to $d=128$, the number of prototypes is $K=64$, and the dataset contains $N=10^4$ samples. Prototype values are represented using 8-bit precision, while ADC resolutions of 6 and 8 bits are considered to study the impact of quantization on energy consumption and latency.
 
The resulting prototype memory requirement is
\begin{equation}
M_{\mathrm{proto}}
=Kdb_p
=64\times128\times8
=65{,}536~\mathrm{bits}
=8{,}192~\mathrm{bytes}
\approx 8~\mathrm{KB}.
\end{equation}
This value represents prototype-bank storage only; it excludes
encoder parameters, intermediate activations, input data, and
assignment-related peripheral circuitry.
\subsection{Model Architectures}
Three representative encoder architectures are considered to evaluate the impact of model complexity on latency and memory footprint.
\subsubsection{Fully Connected Autoencoder (FCAE)}

The FCAE employs a symmetric multilayer perceptron architecture
\begin{align}
784 \rightarrow 512 \rightarrow 256 \rightarrow 128 \rightarrow 256 \rightarrow 512 \rightarrow 784.
\end{align}

The network contains approximately
$P_{\text{FCAE}} \approx 1.1 \times 10^6$ parameters, 
corresponding to a memory footprint of approximately
$1.1 \text{ MB}$.

\subsubsection{Convolutional Autoencoder (CAE)}
The CAE consists of a compact convolutional encoder-decoder architecture with a latent dimensionality of $d=128$. The model contains approximately 
$2 \times 10^5$ parameters, and requires roughly 
corresponding to:
$200 \text{ KB}$ of parameter storage.

\subsubsection{Pretrained Autoencoder (PT-AE)}

The PT-AE utilizes a pretrained feature extraction backbone followed by a lightweight decoder. The resulting architecture contains approximately 
$5 \times 10^6,$ parameters and occupies roughly 
5 \text{ MB} of memory.

\section{Hardware Evaluation}
This section presents an analytical comparison of
memory-centric approaches for prototype assignment.
We consider compute-in-memory (CIM), which performs
vector--prototype comparisons through in-memory
multiply--accumulate operations, and differential
content-addressable memory (diff-CAM), which performs
associative similarity search. The estimates in this
section concern the prototype-assignment stage and
should be distinguished from the computational cost
of the encoder that produces the latent vectors.

The comparison uses a representative configuration
with latent dimensionality $d=128$, $K=64$ prototypes,
and $N=10^4$ query vectors. Prototype values are
assumed to use 8-bit representation, while 6-bit and
8-bit ADC scenarios are considered where applicable.
All reported hardware costs are analytical estimates
under the stated assumptions; they are not measurements
from a fabricated or fully implemented accelerator.



The parameter-storage estimates assume 8-bit weight
quantization, corresponding to approximately one byte
per parameter. Activation-memory estimates depend on
the intermediate feature-map dimensions and the assumed
activation precision. The reported memory values are
analytical estimates rather than measurements from a
hardware implementation.
\begin{table}[h]
\centering
\begin{tabular}{lccc}
\toprule
Model & Weights & Activations & Total \\
\midrule
FCAE & 1.1 MB & 0.1--0.3 MB & $\sim$1.5 MB \\
CAE & 0.2 MB & 2--10 MB & 3--12 MB \\
PT-AE & 5 MB & 20--100 MB & 25--120 MB \\
\bottomrule
\end{tabular}
\caption{Memory footprint breakdown during inference.}
\end{table}

\subsubsection{CAM-Based Energy Estimation}
To estimate the energy consumption of CAM-based clustering
accelerators, we assume that each prototype comparison is
performed through a single associative search operation.
For a latent representation of dimension $d$ and a codebook
containing $K$ prototypes, the energy required to process one latent vector is approximated by
\begin{equation}
E_{\mathrm{point}} = K E_{\mathrm{match}},
\label{eq:cam_energy}
\end{equation}
where $E_{\mathrm{match}}$ denotes the energy of a single CAM
matching operation.

For a dataset containing $N$ latent vectors, the total energy is
\begin{equation}
E_{\mathrm{total}}
=
N K E_{\mathrm{match}}.
\label{eq:cam_total}
\end{equation}
Based on representative values reported for modern associative
memory architectures, we assume
$E_{\mathrm{match}}=20$ pJ for K-Means,
$25$ pJ for FCM due to fuzzy membership computation,
and $35$ pJ for GMM because of probabilistic likelihood
evaluation.

For the evaluated configuration
($N=10^4$, $K=64$, $d=128$),
this results in estimated total energies of
$12.8~\mu$J, $16~\mu$J, and
$22.4~\mu$J for K-Means, FCM, and GMM,
respectively.

\subsubsection{CAM Area Estimation}

\paragraph{K-Means and FCM}

The required CAM storage scales linearly with the number of
stored prototypes and the latent dimensionality.
Ignoring peripheral circuitry, the number of CAM cells is

\begin{equation}
N_{\mathrm{cells}}=K d.
\end{equation}

Assuming an area of approximately
$20~\mu\mathrm{m}^2$ per CAM cell,
the total storage area becomes
\begin{equation}
A=K d A_{\mathrm{cell}}.
\end{equation}
For $K=64$ and $d=128$,
the required storage consists of $8192$ cells,
corresponding to an estimated silicon area of
approximately $0.164~\mathrm{mm}^2$.

For GMM-based clustering,
additional parameters (e.g., covariance information)
must also be stored.
Assuming an effective storage overhead of approximately
$3\times$, the estimated area increases to
$0.492~\mathrm{mm}^2$.

\subsubsection{Impact of ADC Precision}
The precision of the ADC directly affects the dynamic energy consumption of analog CAM architectures.
Reducing the ADC resolution lowers switching activity
and comparator complexity, thereby decreasing the
energy required per associative search.

In this work, a 6-bit ADC is assumed to reduce the
matching energy by approximately 25\% compared to
an 8-bit implementation,

\begin{equation}
E_{6\mathrm{b}}
\approx
0.75 E_{8\mathrm{b}}.
\end{equation}
Although lower precision improves energy efficiency,
higher-resolution ADCs generally provide improved
numerical stability and clustering fidelity,
particularly for probabilistic methods such as GMMs.

\subsubsection{SRAM-Based Energy Estimation}

Unlike CAM architectures, SRAM-based accelerators perform
distance computations through explicit multiply--accumulate
(MAC) operations.
The computational complexity therefore scales as

\begin{equation}
N_{\mathrm{MAC}}
=
N K d.
\end{equation}

For the evaluated configuration
($N=10^4$, $K=64$, $d=128$),
this corresponds to approximately
$8.2\times10^7$ MAC operations per clustering iteration.

Under the assumptions used in the analytical model,
CAM-based prototype matching may reduce the estimated
energy associated with vector--prototype comparisons
relative to explicit MAC-based computation in SRAM.
The magnitude of this potential benefit depends on
the matching-energy assumptions, memory technology,
ADC implementation, peripheral circuitry, and
available parallelism. The present analysis does
not establish the energy, latency, or area of a
fabricated or fully implemented accelerator.
\subsection{Discussion of ADC precision}

The analytical estimates consider 6-bit and 8-bit ADC
scenarios to illustrate how converter precision may
affect the energy requirements of memory-centric
prototype matching. However, the clustering experiments
reported in this work do not evaluate the effect of
6-bit or 8-bit quantization on the learned latent
representations or cluster assignments. Consequently,
the present analysis does not establish the robustness
of the evaluated representations to ADC quantization
or hardware noise. Evaluating this effect requires
additional experiments in which the latent
representations and, where applicable, the prototype
parameters are quantized before clustering.

\subsubsection{Effect of Latent-Space Dimensionality}

\begin{figure}
    \centering
    \includegraphics[scale=0.37]{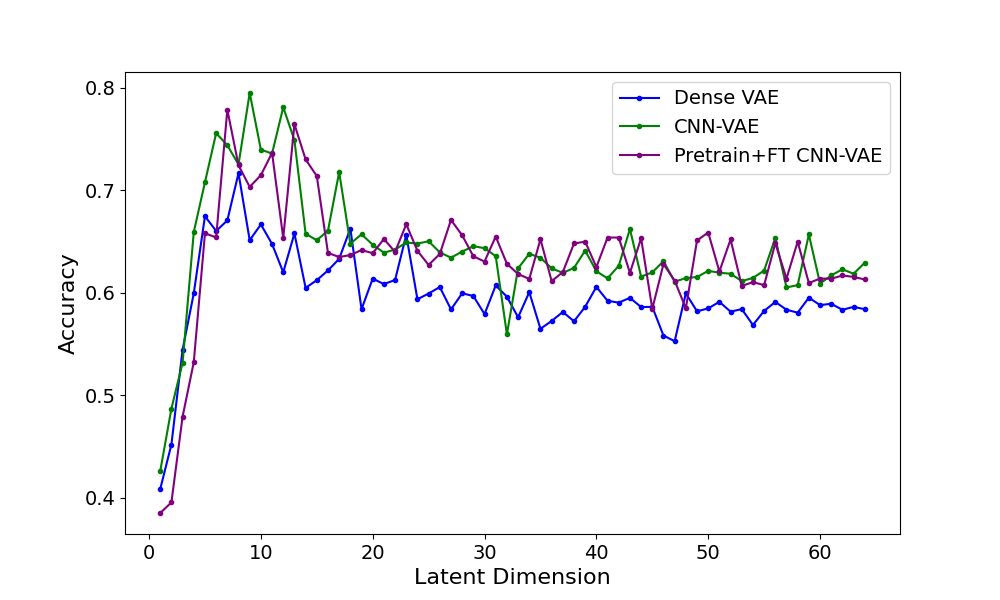}
    \caption{Comparison of the effect of latent-space dimensionality on clustering accuracy for Dense-VAE, CNN-VAE, and pretrained fine-tuned CNN-VAE representations on MNIST.}
    \label{VAE}
\end{figure}

To determine an appropriate latent-space dimensionality, we evaluated the clustering performance of K-means across a range of latent dimensions. As illustrated in Fig.~\ref{VAE}, the highest clustering accuracy on the MNIST dataset is achieved at approximately ten latent dimensions. Based on this observation, we selected a latent dimension of ten for the subsequent experiments. This choice also provides a compact representation while retaining sufficient information for distinguishing the ten digit classes.

\subsection{NMI, ARI, AMI metrics}
\begin{figure*}
    \centering
    \includegraphics[width=0.75\linewidth]{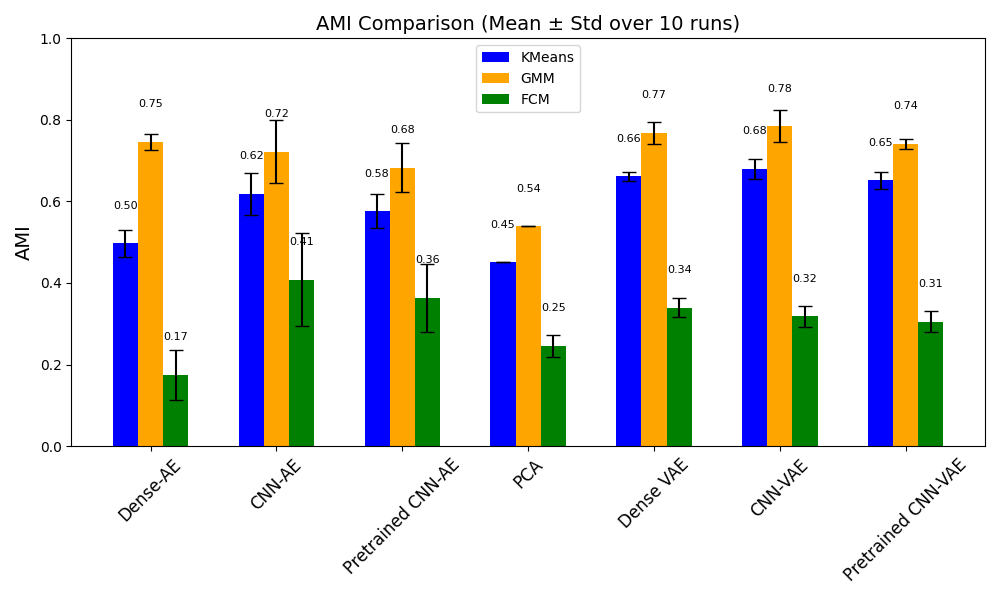}\\
    \includegraphics[width=0.75\linewidth]{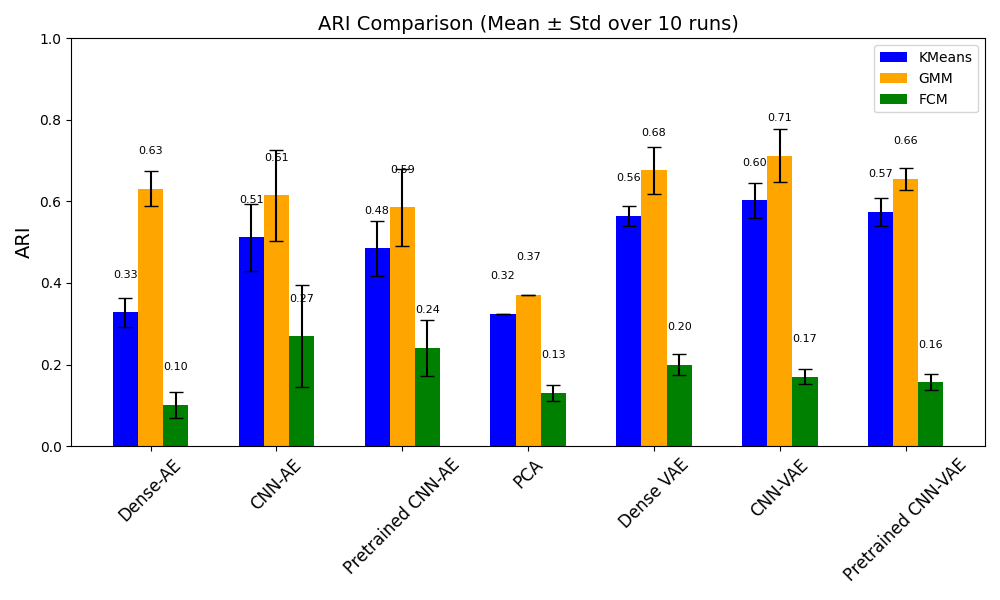}\\
    \includegraphics[width=0.75\linewidth]{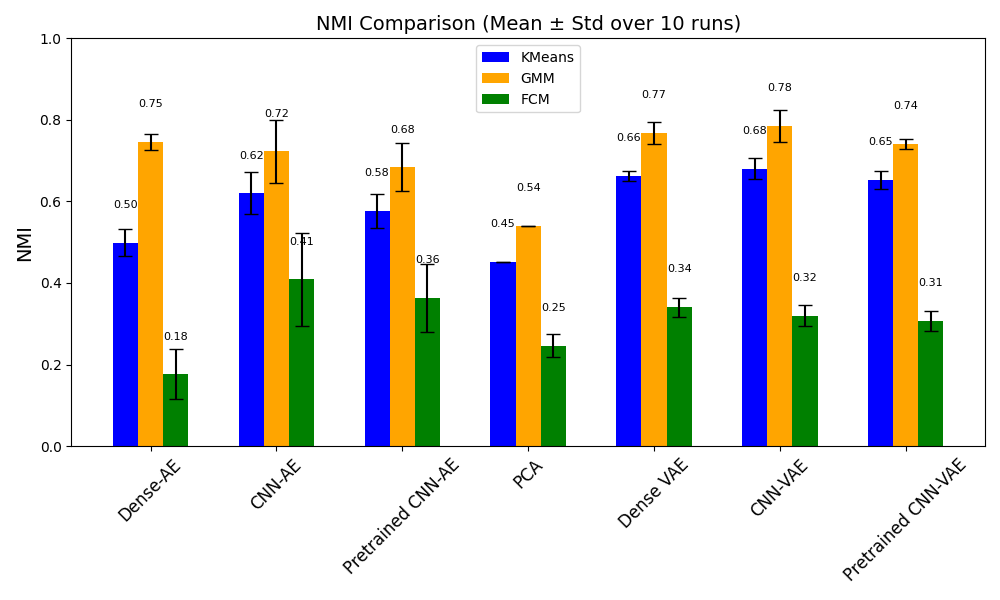}
    \caption{AMI, ARI, and NMI scores on the MNIST dataset in $10$ Trials.}
    \label{fig:AMI_MNIST}
\end{figure*}

\begin{figure*}
    \centering
    \includegraphics[width=0.66\linewidth]{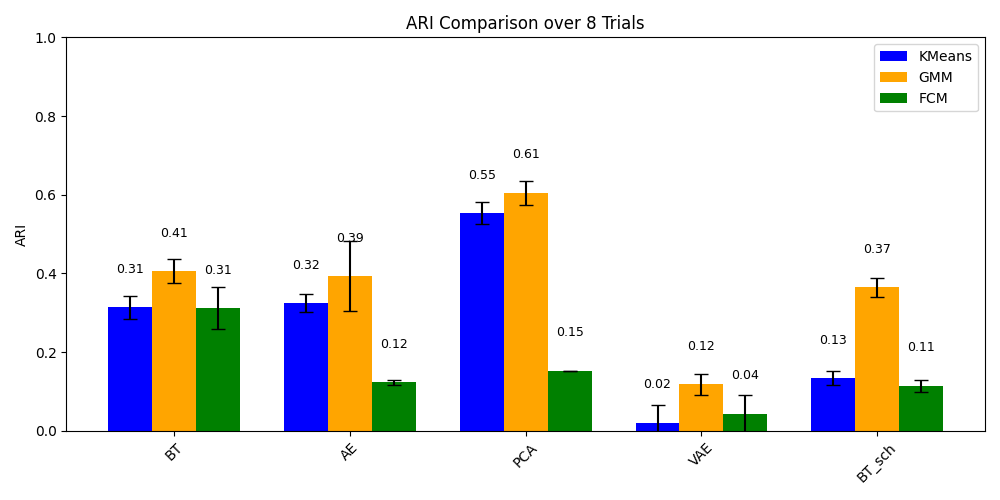}
    \includegraphics[width=0.66\linewidth]{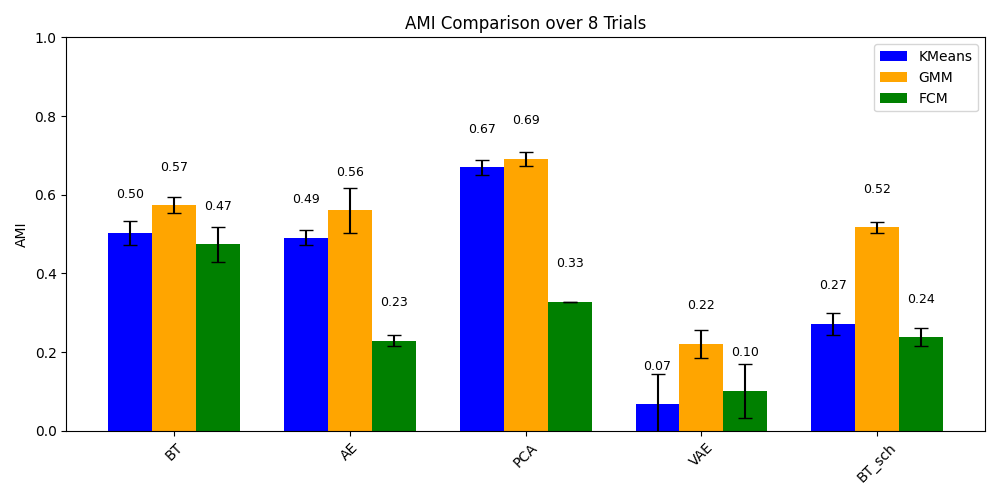}
    \includegraphics[width=0.66\linewidth]{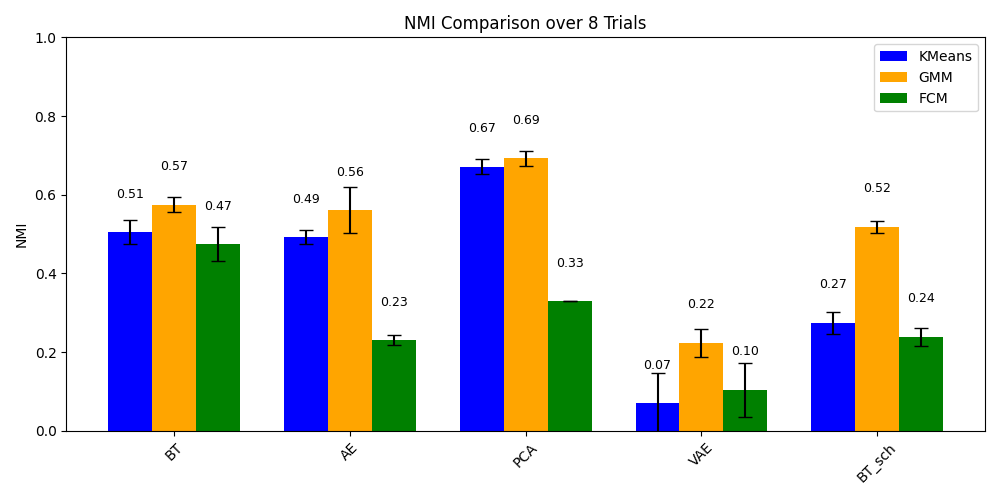}    
    \caption{ARI, AMI, and NMI scores with ResNet feature extraction averaged over $10$ Trials on features.}
    \label{fig:ARI_HOG}
\end{figure*}

\begin{figure*}
    \centering    
    \includegraphics[width=0.66\linewidth]{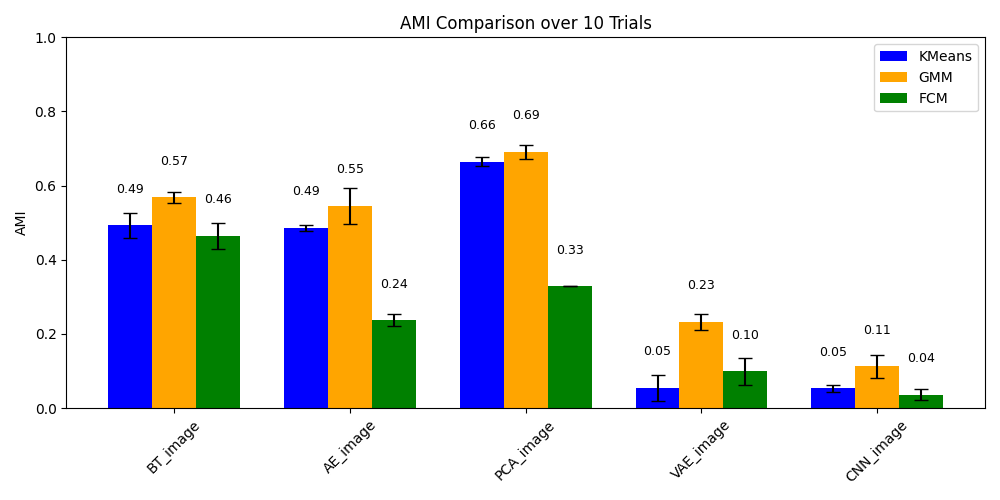}
    \includegraphics[width=0.66\linewidth]{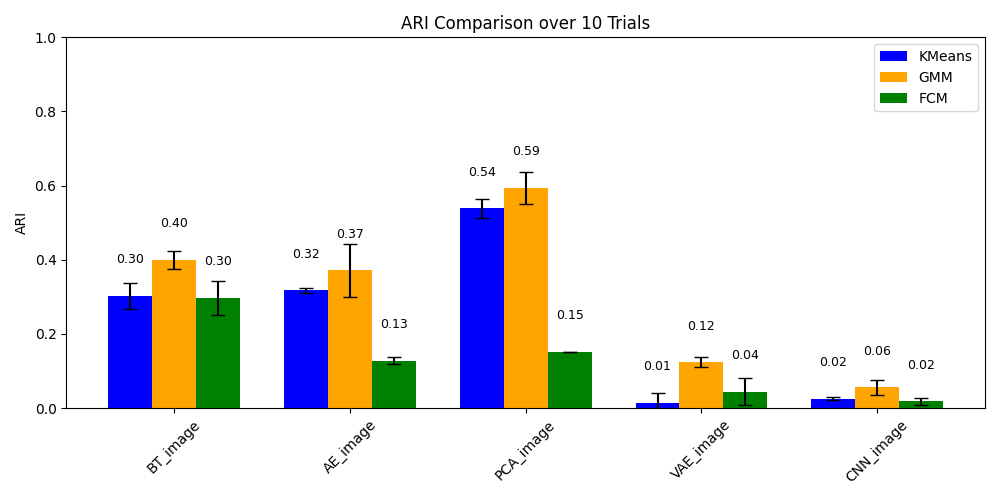}
    \includegraphics[width=0.66\linewidth]{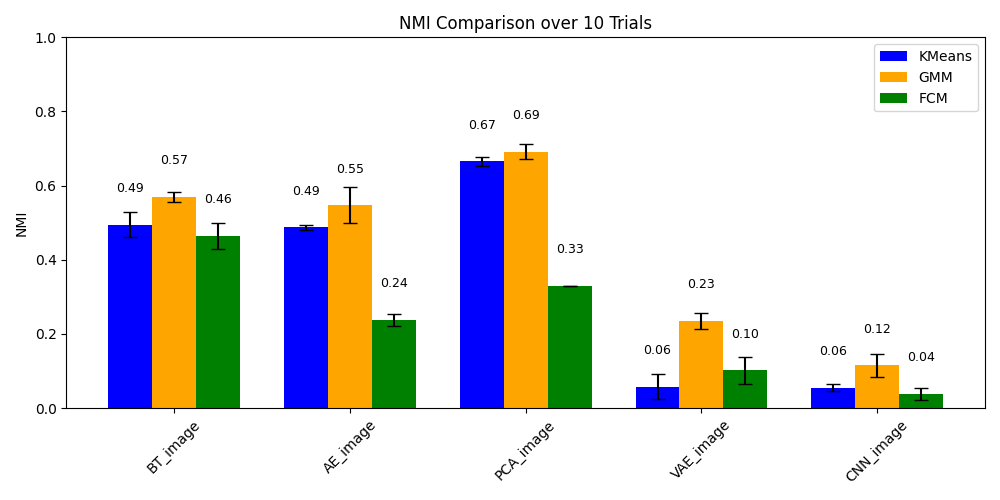}
    \caption{ARI, AMI, and NMI scores with ResNet feature extraction averaged over $10$ Trials on images.}
    \label{fig:AMI_HOG}
\end{figure*}

Figures \ref{fig:AMI_MNIST}, \ref{fig:ARI_HOG}, \ref{fig:AMI_HOG} presents AMI and ARI metrics. 

\subsection{Hardware Efficiency Evaluation}
The prototype-based operations considered within the ClusterEncoder framework can be mapped to either CIM-based vector--matrix multiplication or diff-CAM associative search. These mappings are examined as potential hardware implementations, with different trade-offs in energy, latency, precision, and scalability.
\subsubsection{CIM}
The clustering step consists primarily of distance computations between latent vectors and cluster prototypes, which can be efficiently implemented using MAC operations. Such operations are well-suited for parallel hardware architectures, including systolic arrays and in-memory computing units. Furthermore, hard clustering methods such as K-means reduce inference to nearest-prototype lookup, enabling highly efficient index-based representations.

\textbf{Impact of ADC Precision}
ADC precision plays a critical role in CIM systems, affecting both energy consumption and representation quality.

\begin{itemize}
    \item \textbf{Prototype separation} increases the margin between clusters, making assignments robust to noise
    \item \textbf{Soft assignment} reduces sensitivity to small perturbations
    \item Variational autoencoders impose a probabilistic structure on the latent representation through KL-divergence regularization.\end{itemize}
When GMM-based clustering is applied to VAE latent representations, the resulting probabilistic assignments provide a natural basis for investigating the effects of quantization on cluster assignment.

\textbf{Summary of Hardware benefits}
\begin{table*}[t]
\centering
\begin{tabular}{||c c c c c c ||} 
 \hline
 Architecture & Compute Type & Energy per MAC & Memory Access Energy &Latency Scaling &Parallelism  \\ [0.5ex] 
 \hline\hline
 GPU (Baseline) & Digital (FP16/FP32) & $\sim 1-10pJ$ & High (DRAM-bound) &$\mathcal{O}(K.d)$& Moderate\\
 \hline
 SRAM CIM & Analog/Digital Hybrid  & $\sim 10-100fJ$ & Medium &$\mathcal{O}(K)$ & High  \\
 \hline
 RRAM CIM & Analog In-Memory & $\sim 1-10fJ$ & Very low &$\mathcal{O}(K)$  & Very High\\
 \hline
 Prototype-based search (digital) & Digital + Prototype Lookup & $\sim 1-10pJ$ &  Reduced &$\mathcal{O}(K.d)$& Moderate\\
 \hline
 Prototype-based search (CIM scenario) & Analog CIM + Prototype Bank & $\sim 1-10fJ$ & Very low & $\mathcal{O}(K)$ & Very High\\ [1ex] 
 \hline
\end{tabular}
\caption{Comparison of conventional and CIM-based implementations for prototype-based latent inference.}
\label{tab1}
\end{table*}

\begin{table*}[t]
\centering
\begin{tabular}{||c c c||}
\hline
\textbf{Metric} & \textbf{CIM-Based Prototype Search} & \textbf{diff-CAM Similarity Search}\\
\hline\hline
Core operation & Analog MAC & Associative matching\\
Computation type & Vector--matrix multiplication & Parallel similarity search\\
Latency & $\mathcal{O}(K)$ ADC-limited & Near-constant parallel lookup\\
Energy efficiency & Very high & Extremely high for lookup tasks\\
Memory access & Reduced & Minimal\\
Precision & Moderate to high & Limited by analog matching\\
Scalability & Better for large $d$ & Better for small-to-medium $K$\\
Noise sensitivity & ADC quantization noise & Match-line variation noise\\
Hardware overhead & ADC and peripheral circuits & Larger CAM cell area\\
Best use case & Continuous latent embeddings & Quantized/discrete latent matching\\
\hline
\end{tabular}
\caption{Comparison between CIM-based and diff-CAM-based similarity computation for structured latent representations.}
\label{tab:diffcam_vs_cim}
\end{table*}

Table~\ref{tab:diffcam_vs_cim} summarizes the memory complexity, computational complexity, energy characteristics, assignment mechanisms, and representation properties of the evaluated approaches.

Table \ref{tab1} highlights the hardware efficiency advantages of the proposed ClusterEncoder when deployed on CIM architectures. Compared to conventional GPU-based implementations, CIM enables orders-of-magnitude reductions in energy consumption by performing analog multiply–accumulate operations directly within memory arrays, thereby avoiding costly data movement. When combined with the prototype-based compression of the ClusterEncoder, this results in a significantly reduced memory footprint and improved scalability. In particular, resistive memory (RRAM)-based CIM systems achieve the highest efficiency due to their low energy per operation and massive parallelism. These properties make the proposed method particularly suitable for edge AI and resource-constrained deployments.

\textbf{Hardware Case Study}
To illustrate the practical implications of the proposed framework, we consider a representative deployment scenario with latent dimensionality $d=128$, $K=64$ prototypes, $N=10^4$ samples, 8-bit weights, and ADC resolutions of $6$ and $8$ bits.

For this illustrative prototype-based storage scenario, storing all latent vectors requires approximately 10.24 MB. A representation consisting of a prototype bank and hard assignment indices requires approximately 8 KB for prototype storage and 7.5 KB for assignment indices, giving a total of approximately 15.5 KB. This comparison illustrates the potential storage benefit of prototype-based encoding under the stated assumptions; it is not a measured compression result from the MNIST or STL-10 experiments.

\begin{enumerate}
    \item {Memory comparison}
        \begin{itemize}
            \item Standard autoencoder
                \begin{equation}
                    \mathcal{M}_{\rm AE} = N\cdot d\cdot b =10^4\cdot 128\cdot 8=10.24 MB
                \end{equation}
            \item ClusterEncoder
                \begin{itemize}
                    \item Prototype storage 
                        \begin{equation}
                            \mathcal{M}_{\rm proto} = K\cdot d\cdot b=64\cdot 128\cdot 8=65,536\approx 8 \rm KB 
                        \end{equation}
                    \item Assignment storage (hard):
                    \begin{equation}
                        \mathcal{M}_{\rm assign}=N\cdot\log_2 K= 10^4\cdot 6=60,000 ~\text{bits}\approx 7.5 \rm KB
                    \end{equation}
            \end{itemize}
        \end{itemize}
            Total :
            \begin{equation}
                \mathcal{M}_{\rm ClusterEncoder}\approx 15.5 \rm KB
            \end{equation}
            Comparison ration
            \begin{equation}
                \frac{10.24 \rm MB}{15.5 KB}\approx 660\times
            \end{equation}
    \item Energy Estimation
    Assume:
    \begin{itemize}
        \item Digital MAC: $\sim 1 \rm pJ$
        \item Analog CIM MAC: $\sim 10$\rm fJ
        \item ADC energy:
        \begin{itemize}
            \item 6-bit : $\sim$ 10 \rm fJ
            \item 8-bit: $\sim$ 40 \rm fJ
        \end{itemize}
    \end{itemize}
    \begin{itemize}
        \item Digital (GPU-style)
        \begin{equation}
            E_{\rm digital}
=K\cdot d\cdot 1~\mathrm{pJ}
=64\cdot128\cdot1~\mathrm{pJ}
=8192~\mathrm{pJ}.
        \end{equation}
        \item CIM (6-bit ADC)
        \begin{equation}
            E_{\rm CIM}= k\cdot (10fJ+10fJ)=64\cdot 20fJ=1.28 \rm pJ
        \end{equation}
        \item CIM (8-bit ADC)
        \begin{equation}
            E_{\mathrm{CIM,8b}}
=K\cdot(10+40)~\mathrm{fJ}
=64\cdot50~\mathrm{fJ}
=3.2~\mathrm{pJ}.
        \end{equation}
    \end{itemize}
\end{enumerate}

\subsubsection{diff-CAM }
\textbf{diff-CAM Similarity Measure}

In addition to CIM-based prototype matching, we investigate a similarity-search mechanism based on differential content-addressable memory (diff-CAM). Unlike conventional distance computation using digital multiply--accumulate (MAC) operations, diff-CAM performs similarity matching directly within memory arrays through parallel analog comparison.

Let the latent vector be denoted by
\begin{equation}
z=[z_1,z_2,\dots,z_d],
\end{equation}
and let the prototype vector associated with cluster $k$ be
\begin{equation}
\mu_k=[\mu_{k,1},\mu_{k,2},\dots,\mu_{k,d}].
\end{equation}

The similarity score in diff-CAM is computed through an analog match operation:
\begin{equation}
S_k=\sum_{i=1}^{d} \phi(z_i,\mu_{k,i}),
\end{equation}
where $\phi(\cdot)$ represents the analog matching function of the CAM cell.

For binary or quantized latent representations, the similarity can be approximated using Hamming-style matching:
\begin{equation}
S_k=d-D_H(z,\mu_k),
\end{equation}
where $D_H(\cdot)$ denotes the Hamming distance.

For analog diff-CAM implementations, similarity is proportional to the accumulated match-line discharge:
\begin{equation}
I_{\rm match}\propto \sum_{i=1}^{d}|z_i-\mu_{k,i}|,
\end{equation}
allowing nearest-prototype retrieval directly within the memory array.

Unlike conventional CIM architectures that rely on vector--matrix multiplication,
diff-CAM performs associative matching in parallel across all stored prototypes,
reducing search latency and avoiding repeated MAC accumulation.

\textbf{diff-CAM Energy Model}

Each CAM cell has a parasitic capacitance $C_{DL}$. Assuming a voltage swing from $0$ to $V$, the energy required to charge one cell is:
\begin{equation}
E_{\rm cell}=\frac{1}{2}C_{DL}V^2.
\end{equation}

For one row containing $H$ CAM cells:
\begin{equation}
E_{\rm row}=H\cdot \frac{1}{2}C_{DL}V^2.
\end{equation}

For a CAM array containing $M$ rows:
\begin{equation}
E_{\rm total}=M\cdot H\cdot \frac{1}{2}C_{DL}V^2.
\end{equation}

Including wire resistance effects, the Elmore delay of the diff-CAM array is given by:
\begin{equation}
\tau=\sum_{i=0}^{H}(R_{\rm out}+iR_w)C_{DL}
= C_{DL}\Big[R_{\rm out}H+R_w\frac{H(H-1)}{2}\Big],
\end{equation}
where $R_w$ is the wire resistance and $R_{\rm out}$ is the output resistance.

The corresponding energy efficiency is defined as:
\begin{equation}
\eta=\frac{\tau}{\rm Power}.
\end{equation}

The dynamic power associated with charging the data lines is:
\begin{equation}
P_{DL}=\frac{V_{DD}^2WN}{R},
\end{equation}
while match-line charging and discharge power is:
\begin{equation}
\begin{split}
P_{ML}=\frac{1}{2t_{CLK}}(C_{ML}V_{ML0})^2HN+ \\
\sum_{j=0}^{N}\sum_{i=0}^{H}\frac{1}{2t_{CLK}}
\Big(C_{ML}(V_{ML0}-V_{ML,i,j})\Big)^2.
\end{split}
\end{equation}

\subsection{Impact of ADC precision}

\begin{figure}
    \centering
    \includegraphics[width=0.93\linewidth]{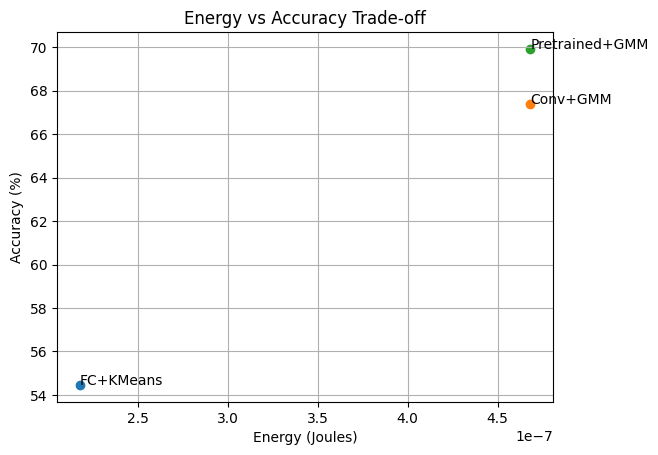}
    \includegraphics[width=0.93\linewidth]{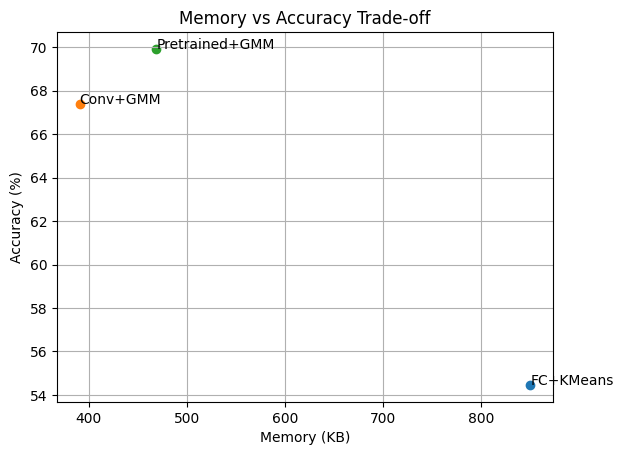}
    \caption{Energy and memory trade-offs}
    \label{fig:placeholder}
\end{figure}

\subsection{Soft K-Means}

K-means uses hard assignments, in which each latent
vector is assigned to its nearest prototype:
\begin{equation}
    k^* = \arg\min_k \|z-\mu_k\|^2.
\end{equation}

Soft K-means replaces hard assignments with
probabilistic assignments:
\begin{equation}
    q(k\mid z)=
    \frac{
    \exp(-\beta\|z-\mu_k\|^2)
    }{
    \sum_j \exp(-\beta\|z-\mu_j\|^2)
    }.
\end{equation}

The parameter $\beta$ controls the sharpness of the
assignments. Small values of $\beta$ produce softer
assignments, whereas large values increasingly
concentrate the probability on the nearest prototype,
approaching hard K-means assignments.

Equation~\ref{Eqexp} expresses the corresponding
unnormalized assignment scores, without the
normalization term.

\subsection{ Vector Quantization Relaxations}

In VQ-VAE, the assignment is usually hard:
\begin{equation}
    k^*=\mathbf{argkmin}_k\parallel z-e_k\parallel^2.
\end{equation}

Many differentiable variants use
\begin{equation}
    q(k\mid z)=\mathbf{softmax}(-\tau \parallel z-e_k\parallel^2),
\end{equation}
where $\tau$ is a temperature parameter.

Again, the same form appears.

We define a soft cluster assignment by interpreting cluster centers as components of an isotropic Gaussian mixture. The assignment probability of latent embedding z to cluster k is
\begin{equation}
    q(k\mid z)=\sum j\exp(-\parallel z-\mu_j\parallel)^2/\tau)\exp(-\parallel z-\mu_k \parallel^2/\tau),
\end{equation}

where $\tau$ controls the sharpness of the assignments. As $\tau\rightarrow0$, the assignments converge to hard clustering, whereas larger values preserve uncertainty and allow smooth latent transitions.
\end{document}